\documentclass[twocolumn]{aastex63}

\usepackage{xcolor}
\usepackage{comment}
\usepackage{import}
\usepackage{color}
\usepackage{listings}
\usepackage{amsmath}
\usepackage{xspace}
\usepackage{csvsimple}
\usepackage{float}

\newcommand{\SK}{\citetalias{SandfordKipping2019}\xspace}

\DeclareUnicodeCharacter{2212}{-}
\begin{document}

\defcitealias{SandfordKipping2019}{SK19}

\author[0009-0004-0227-4205]{Genevieve Pereira}
\affiliation{Department of Astronomy, University of Michigan, 1085 S. University Ave, Ann Arbor, MI 48109-1107, USA}
\affiliation{SETI Institute, Mountain View, CA 94043, USA}
\author[0000-0002-9751-2664]{Isabel Angelo}
\affiliation{SETI Institute, Mountain View, CA 94043, USA}
\author[0000-0002-8604-106X]{Vishal Gajjar}
\affiliation{SETI Institute, Mountain View, CA 94043, USA}
\author[0000-0003-0822-1839]{Emily Sandford}
\affiliation{Leiden Observatory, University
of Leiden, Einsteinweg 55, NL-2333 CC Leiden, The Netherlands}

\title{On the Detectability of Planetary Shape Distortions with Shadow Imaging}
\begin{abstract}
Transit light curves present an exciting opportunity to search for anomalous transiting objects and potential Dyson structure candidates, which may manifest as unusual non-spherical transit phenomena. Shadow imaging provides a promising approach to recover shape information of transiting objects by attempting to reconstruct a two-dimensional opacity maps of their silhouettes from their one-dimensional light curve without requiring strong assumptions about their shapes in advance. In this analysis, we tested the performance of shadow imaging on tidally distorted exoplanets, whose shapes have been independently constrained using analytical models. We used EightBitTransit to model TESS and CHEOPS light curves of two oblate planets, WASP-12b and WASP-103b, and the JWST light curve of one spherical planet, WASP-107b. We supplement these findings with injection/recovery experiments with simulated transits for a range of planet sizes and oblateness values. Surprisingly, we find that our ability to recover planetary shape distortions with EightBitTransit is limited even with clean, simulated light curves of large, highly oblate planets. In this analysis, the detectability and interpretation of planetary shape distortions are limited by several factors, including the intrinsic degeneracies of shadow imaging, photometric noise, finite time sampling, and underlying model assumptions. For the real targets, uncertainties associated with these model assumptions can be comparable to the expected oblateness signal. These results demonstrate both the potential and current limitations of shadow imaging as a generalized method for identifying non-spherical transiting objects. We also comment on ways to mitigate these challenges in the future.

\end{abstract}
\section{Introduction}\label{sec:introduction}

Large-scale transit surveys like Kepler and TESS are responsible for detecting a large fraction of known exoplanets, paving the way for single-planet and demographic studies of how planets form and evolve. While these surveys were designed primarily to detect spherical, transiting exoplanets, a number of non-spherical transiting objects have been discovered in these datasets, from transiting exo-comets and disintegrating planets with long, dusty tails \citep[see for example][]{Zieba2019, Rappaport2012, Hon2025} to tidally distorted planets and candidate planet-moon systems \citep[e.g., ][]{Akinsanmi2024, Teachey2018}. These detections are particularly meaningful in the context of the Search for Extraterrestrial Intelligence (SETI), as it has been theorized that planetary-scale engineering structures like Dyson structures and Dyson swarms may manifest as non-spherical transiting phenomena \citep{Korpela2015}.

Analytic models are a viable means of characterizing non-spherical transiting objects; however, in assuming some parametric model for the system, they are limited in scope to specific types of systems that satisfy strong assumptions about the transiting object’s nature. For example, ellipsoidal models work well for detecting tidally distorted planets, and models assuming spherical satellites accurately represent planet-moon systems \citep[see for example][]{Akinsanmi2019, Cassese2024, Kipping2011}. Still, these methods are not agnostic to the transiting object shape, and instead are built to identify specific phenomena within transit datasets. Characterizing objects with different or more complex structures that don’t fit neatly into these categories remains an active area of study.

Shadow imaging, which attempts to reconstruct an object’s silhouette from its primary transit light curve, is a promising means of building a generalizable tool for characterizing non-spherical transiting objects because it is agnostic to the shape and underlying physics of the object. Indeed, \citealt{SandfordKipping2019} (hereafter \SK), expanded upon methods typically used in eclipse mapping and starspot inversion to build a numerical model that discretized the object’s silhouette into a grid of pixels with fixed opacity (in other words, the object’s “shadow image”). While this approach was shown to predict reasonable shadow images for the TRAPPIST-1c/e/f triple transit and multiple dips of Boyajian’s star, the problem of mapping a 1D light curve to a 2D pixel grid is subject to numerous degeneracies, and the degree to which these methods can be used to detect and classify non-spherical transiting objects more generally is not well-studied.

Tidally distorted planets provide a unique opportunity to test shadow imaging performance for two main reasons. First, because we can estimate their shape independently with analytical models, we have a ground truth shape that we can test our shadow image predictions against. Second, because numerous tools exist to simulate transits of ellipsoidal planets with a variety of parameterizations-- see for example {\tt squishyplanet} \citep{Cassese2024}, {\tt JoJo} \citep{Liu2025}, and {\tt eclipsoid} \citep{Dholakia2025}-- supplementing findings with simulated data is straightforward. 

Here we present our investigations into shadow imaging as a means of detecting tidal deformations in photometric time series data. We used EightBitTransitGPU\footnote{\url{https://github.com/d-giles/EightBitTransitGPU}}, which uses a GPU-compatible implementation of the numerical framework from \SK to perform light curve inversion, whereby a 1D light curve is mapped to a 2D opacity grid that represents the silhouette of the transiting object. We pressure tested these methods on three test cases: WASP-12b, WASP-103b, and WASP-107b. The former two planets are known to possess signatures of oblateness in their light curve based on analytical modeling \citep{Akinsanmi2024, Barros2022}. WASP-107b, on the other hand, is thought to be spherical based on similar analyses \citep{Sing2024}. We also tested these methods on their ability to recover reasonable images from simulated light curves of ellipsoidal planets using \texttt{squishyplanet} \citep{Cassese2024}, with the aim of quantifying the region of planet size and oblateness parameter space in which shape distortions are detectable. 

The following sections are organized as follows: Section \ref{sec:eightbittransit} provides an overview of the numerical methods we used to infer shadow images from transit light curves. We provide results and interpretations from experiments with real and simulated light curves in Sections \ref{sec:realdata} and \ref{sec:simdata}, respectively. Finally, we highlight shadow imaging challenges and considerations in Section \ref{sec:discussion} and summarize our conclusions in Section \ref{sec:conclusion}.

Throughout our analysis, we uncovered several complicating factors and important considerations to make when predicting and interpreting shadow images of transiting objects. While some of these factors are generally noted in previous works (see for example, \SK, \citealt{Cassese2024, Akinsanmi2019}), we do not see a single, in-depth discussion of the challenges and considerations for performing generalized shadow imaging with data from current transit surveys. We summarize these findings and contextualize our results within them in Section \ref{sec:discussion}, and provide discussion on their implications for future shadow imaging analyses. Finally, we summarize our conclusions in Section \ref{sec:conclusion}.

\section{Methods: EightBitTransit}\label{sec:eightbittransit}

To perform shadow imaging of our transit light curves, we used the publicly available Python package EightBitTransitGPU, an adapted version of EightBitTransit\footnote{\url{https://github.com/esandford/EightBitTransit}}, which models light curves as opacity grids transiting a limb-darkened host star according to methods outlined in \SK. EightBitTransit considers a pixel grid of size $N \times M$ that exists in the $X-Y$ sky-projected plane with the observer at $Z = +\infty$, with parameters $N$ and $M$ representing the number of rows and columns in our grid. This grid moves along the $X$ axis, transiting a star at a given constant velocity $v \equiv dX/dt$, in units of $\text{day}^{-1}$. The grid is defined such that its vertical height is equal to the diameter of the star, which sets the width $w$ of each pixel as $w = 2/N$. With this model, EightBitTransit can analytically generate a light curve from a pixelated opacity grid and, conversely, numerically reconstruct the grid from a light curve using the inversion algorithms discussed in Section \ref{sec:eightbittransit}. For this analysis, we are interested in EightBitTransit’s ability to produce accurate pixelated opacity grid shadow images from light curves (hereafter, shadow imaging).

Shadow imaging is inherently a degenerate problem. To find the grid of opacity that produces a particular light curve, one must infer a 2D solution from a 1D data product. This means that there are multiple distributions of opacity that can generate the same light curve. \SK identifies three main sources of degeneracy: the flip degeneracy, in which opacity at a non-zero impact parameter will produce the same light curve as that same opacity reflected across the horizontal midplane; the arc degeneracy, in which varied opacity along a pair of semicircular arcs will produce the same light curve as an opaque point source; and the stretch degeneracy, in which, within an arbitrarily small measurement uncertainty, a wide shape traveling at a high velocity will produce the same light curve as a narrow shape traveling at a slower velocity. For individual systems where the orbit is known, we can fix the grid velocity to the Keplerian velocity to remove stretch-degenerate solutions. However, these systems are still subject to arc- and flip-degenerate solutions.

EightBitTransit has previously demonstrated its ability to recover informative shadow images from observations of real astrophysical systems. For example, \SK used it to successfully recover shadow images of the simultaneous transits of TRAPPIST-1c, 1e, and 1f that matched the known planetary configuration. Although point-like planets were reconstructed as arc-degenerate shapes in the shadow image, the expected locations of the planets were recovered and consistent with the observed planet periods. The reconstruction was also limited by the model’s assumption that the entire opacity grid crosses the star at a single velocity, where in reality the three planets move independently. When applied to two dips in Boyajian’s Star, EightBitTransit produced qualitatively similar results across all four inversion algorithms, and the reconstructions of the two events resembled one another. Transparent gaps in these images suggested structured occulters, which is consistent with current interpretations in the field \citep{Bodman2016, Wright2016, Katz2017, Boyajian2018}. However, the physical structures in these images remained difficult to interpret due to flip and arc degeneracies and the low grid resolution, limited by the cadence of the original Kepler observations, which means the small-planet limb darkening approximation used for the shadow image light curves is inapplicable. The success and limited interpretability of these results provide useful context for our own experiments, as discussed further in Section \ref{sec:discussion}.

To infer a shadow image from a light curve, EightBitTransit first calculates the light-curve contribution of every grid pixel by determining the flux decrement that would be produced for each pixel if it were fully opaque, and performs this calculation at every observed time. Its inversion algorithms then use this to determine the combination of pixel opacities in an opacity grid that best reproduces the observed light curve. To perform this inversion, EightBitTransit offers a variety of algorithmic approaches to numerically determining the opacity grid that best describes a particular transit light curve. We limit our analysis to a subset of these algorithms that produced the most reasonable predictions for our observed transit light curves: SART, CLSQ, arc combinatorics, dF/dt parsimony, and arc averaging. We also considered the brute-force inversion algorithm from \SK, which would allow us to restrict each pixel to a binary opacity of either 0 or 1, but found its computational cost makes it impractical for the full simulation grid considered here. We provide brief descriptions of the five algorithms we used in the remainder of this section, but a more in-depth exploration of these algorithms can be found in \SK. 

The first algorithmic approach we used to solve for the pixel opacities is the Simultaneous Algebraic Reconstruction Technique (SART). SART begins with an initial opacity distribution, typically where all pixels in the opacity grid are set to 0.5, and iteratively adjusts the pixels to reduce the residuals between the observed light curve and the light curve generated by the reconstructed grid. Because pixels located symmetrically above and below the stellar midplane have identical effects on the light curve, the algorithm solves for only the upper half of the grid before reflecting the solution across the midplane. The resulting pixels are constrained to the range [0, 1] and the opacity of the two leftmost columns is set to zero to suppress edge effects. SART generally produces smooth, diffuse reconstructions in which opacity is distributed along arc-like structures, particular for solid shapes and point sources. It is particularly successful at producing accurate light curves for non-binary opacity grids, which physically represent planet systems with moons, rings or dust tails. 

We also reconstructed the opacity grids using a constrained least squares (CLSQ) algorithmic approach. CLSQ expresses the observed light curve as a linear combination of the flux decrements produced by the individual grid pixels and directly solves for the opacity values that minimize the squared residuals between the observed and modeled light curves, with every fitted opacity constrained to the range [0, 1]. As with SART, CLSQ imposes symmetry about the stellar midplane by folding the grid in half, adding each row to its mirror-image row, and fitting only the reduced half-grid before reflecting the solution back to the full grid. The opacity of the two leftmost columns are set to zero to suppress edge effects. CLSQ reconstructions are characterized by opacity distributed along intersecting arcs, with a concentrated cluster near the center of the grid.

The third approach we implemented is arc combinatorics. This algorithm assigns opacity in discrete units of 0.5 to the limb pixels at each time step. At each time step, the algorithm counts the number of available limb locations that can hold a 0.5-opacity unit, and separately calculates how many of such units are needed to account for the observed change in flux at that time step. It then evaluates every possible combination of limb pixels that satisfy that calculation and selects the arrangement that best matches the observed rate of change of flux in the light curve. The per-time step results are averaged all in-transit time steps and re-normalized to match the observed transit depth. Arc combinatorics exploits the arc degeneracy, so while it tends to push opacity too far toward the top and bottom edges of the grid, it also captures sharp vertical features and narrow high-impact-parameter structures well.

We include two other algorithms that are consistently less successful at matching the observed light curve in our analysis, parsimonious opacity assignment (hereafter ``dF/dt parsimony") and arc averaging. These algorithms fit directly to the time derivative of the light curve rather than the light curve itself, and both average per-time step solutions over the full transit before re-normalizing to the observed transit depth. They differ in how they distribute opacity among the limb pixels at each step. Arc averaging spreads the derivative's implied opacity evenly across all limb pixels at each timestep, weighted by sin$^{-1}$ to counteract the arc degeneracy's natural opacity distribution. This algorithm produces smooth, dispersed, arc-shaped solutions that match extended, centrally concentrated shapes well but round off sharp light-curve features and struggle with grazing shapes. dF/dt parsimony instead tries to explain the same derivative signal with as few opaque pixels as possible, starting from the pixel with the largest change in overlapping area between the star and opacity grid at a given time step and working outward until the required change in flux is accounted for. Since pixels near the midplane always have the largest overlap-area change, this approach is even more strongly biased toward the midplane than arc averaging, making it particularly poor at recovering high-impact-parameter or grazing features.

\section{Shadow Image Predictions with Real Data}\label{sec:realdata}

\subsection{Transit Observations}\label{transitobservations}

We used EightBitTransit to recover shadow images from four light curves of three unique planets: WASP-12b, WASP-103b, and WASP-107b. Each of these planets’ oblateness has been constrained by analytical methods that are independent to the shadow imaging methods we use in this analysis. Thus, they provide an ideal means of testing the success of shadow imaging, as the ground truth shape that we wish to recover is known. For each planet, we used the same instrument and dataset from which the oblateness signatures were originally recovered. Since these light curves were observed by different instruments, they required fine-tuned data processing methods as outlined in the remainder of this section. Table \ref{tab:transit_observations} shows a high-level summary of our transit observations, and plots of our final phase-folded light curves are shown in the left panel of Figure \ref{fig:1}.

\begin{deluxetable*}{ccccccc}\label{tab:observations}
\centering
\tabletypesize{\scriptsize}
\tablewidth{0pt}
\tablecaption{Overview of Transit Observations and EightBitTransit Model Parameters}
\tablehead{
\colhead{Planet Name} & \colhead{Data Source} & \colhead{Grid Dimensions} & \colhead{Grid Velocity} & \colhead{Limb Darkening} & \colhead{N$_{\rm transits}^{\dagger}$} & \colhead{Binned} \\
\colhead{} & \colhead{} & \colhead{(N $\times$ M)} & \colhead{[$R_\star$/day]} & \colhead{Coefficients*} & \colhead{} & \colhead{Cadence}
}
\startdata
 WASP-12b & CHEOPS & 20$\times$15 & 17.5 & 0.15, 1.2, -1.1, 0.36 & 21 & 60\\
 WASP-12b & TESS & 20$\times$15 & 17.5 & 0.15, 1.3, -1.2, 0.40 & 41 & 60\\
 WASP-103b & CHEOPS & 12$\times$12 & 20.3 & 0.038, 1.4, -1.2, 0.37 & 12 & 120\\
 WASP-107b & JWST & 33$\times$27 & 18.2 & 0.52, -0.18, 0.08, -0.024 & 1 & 20\\
\enddata
\label{tab:transit_observations}
\tablecomments{\\ $^*$For all planets, we model limb darkening using a four-parameter nonlinear stellar intensity profile with coefficients $c_1$, $c_2$, $c_3$, and $c_4$ \citep[see][]{MandelAgol2002, Kreidberg2015}.\\
$^{\dagger}$Denotes the number of transits in the pre-phase folded signal; shadow imaging is performed on binned, phase-folded light curves.}
\end{deluxetable*}

For shadow imaging, we chose to use the phase-folded transits, when possible, for three reasons. First, it increases the signal-to-noise ratio of individual flux measurements. Second, if enough transits are available, phase-folding allows us to bin the data to a shorter cadence (i.e., finer time resolution) than the single transit observations. This allows us to model finer-resolution pixel grids in shadow imaging, which increases our sensitivity to smaller-scale shape distortions (see Section \ref{sec:data_quality} for a more detailed discussion about grid resolution). Third, in an event where there are observing gaps in individual transits (as is the case for CHEOPS observations of WASP-103b and WASP-12b), phase-folding produces a binned light curve with more complete phase coverage throughout the planet transit.

Signatures of planetary tidal distortions are most prominent at ingress and egress, where the object’s light curves differs most significantly from that of a spherical transiting object \citep[see for example][]{Cassese2024}. For phase-folded transits, the morphology of the transit ingress and egress depends strongly on the accuracy of the transit midpoint times used in phase-folding; inaccurate transit times means individual transits will be shifted in time relative to one another in the folded light curve, smearing and distorting the binned flux most significantly at ingress and egress \citep{Gilbert2025, Kipping2014}. Thus, any errors in phase-folding introduced by inaccurate orbital periods or transit timing variations (TTVs) will propagate through to produce inaccurate shape predictions in shadow imaging. To account for this, we phase-fold each light curve according to individual transit times reported in the literature (except in the case of WASP-107b, since we only use a single transit for this planet). 

\subsubsection{WASP-12b}

WASP-12b is an ultra-hot Jupiter orbiting a $1.33M_\odot$ star that was predicted to be significantly tidally deformed based on dynamical analyses \citep{Correia2014, Wahl2021, Leonardi2024}. Recently, \citet{Akinsanmi2024} detected tidal deformations in WASP-12b via analytic phase curve modeling, where an ellipsoidal planet model with tidal love number $h_2=1.55^{+0.45}_{-0.49}$ was favored over the best-fit spherical model by a Bayes factor of 6.7. These results were based on joint modeling of the planet’s TESS and CHEOPS phase curves, as well as its \textit{Spitzer} primary transit curve. Based on the reported ellipsoidal axis measurements, we calculated an oblateness of $f_1$=0.19 for the planet, where $f_1$ is defined as the fractional difference between the planets' polar and longest equatorial radii. 

For our analysis, we fit shadow imaging models to light curves of WASP-12b from TESS and the CHaracterizing ExOPlanet Satellite \citep[CHEOPS;][]{Benz2021}. Following Akinsanmi et al. 2025, we used 2-minute cadence TESS data processed by the TESS-SPOC pipeline, which detrends the light curve to remove variations due to instrumental systematics \citep{Caldwell2020}. We downloaded 41 primary transits of WASP-12b observed over four TESS sectors\footnote{TESS-SPOC light curves of WASP-12b are published for six sectors, however, individual transit times needed for phase-folding were only published for the first four.}, with an observation baseline spanning nearly two years, from 2019-12-24 to 2021-12-02. CHEOPS observations of WASP-12 were taken at 60-second cadence spanning 2021-01-12 to 2022-02-18,  observing a total of 21 primary transits. These observations were reduced by the CHEOPS data reduction pipeline \citep{Hoyer2020}, however, some remains noise in the light curves due to the instrument’s rotating field of view. We note that while this noise was treated simultaneously with transit modeling for both WASP-12b and WASP-103b to recover their ellipsoidal parameters analytically \citep[see][]{Akinsanmi2024, Barros2022}, treating non-Gaussian noise in our light curves is beyond the scope of this paper (see \ref{sec:data_quality} for discussion on non-Gaussian noise). 

The issue is of inaccurate transit times in phase-folding is of particular importance for WASP-12b, whose orbit is known to be tidally decaying \citep{Yee2020}. To account for this, we phase-folded according to individual transit times of WASP-12b reported in \citet{Wong2022} and \citet{Akinsanmi2024} to produce phase-folded TESS and CHEOPS light curves, respectively. We then binned the phase-folded light curves to 60-second cadence. The final TESS and CHEOPS light curves of WASP-12b are shown in the left panel of Figure \ref{fig:1}.

\subsubsection{WASP-103b}

WASP-103b is an ultra-hot Jupiter orbiting a $1.20M_\odot$ host star. It was initially thought to be tidally deformed due to its large radius and close-in orbit \citep{Correia2014, Southworth2015, Akinsanmi2019, Wahl2021}. Signatures of this tidal deformation were observed in \citet{Barros2022}, which used a Gaussian process to model instrumental systematics and similar model parameterization to \citet{Akinsanmi2024} to fit an ellipsoidal model to CHEOPS, Spitzer and HST light curves and predict a second-degree radial Love number of $h_2 = 1.59^{+0.45}_{-0.53}$ with 3$\sigma$ significance. Ellisoidal axis measurements for the planet reported in \citet{Southworth2015} yield an oblateness estimate of $f_1$=0.11. For our analysis, we used the light curve published in \citet{Barros2022}, which includes 12 transits observed between 2020-04-18 and 2020-06-21. We phase-folded the WASP-103 light curve using individually calculated transit times, which were obtained as part of the instrumental noise and transit modeling procedure in \citet{Barros2022}, and binned the phase-folded light curves to 120-second cadence.

\subsubsection{WASP-107b}

Unlike WASP-12b and 103b, WASP-107b is most likely spherical. WASP-107b is warm, Neptune-mass Jupiter-sized planet that is thought to be highly inflated and tidally locked around its $0.68M_\odot$ host star \citep{Piaulet2021, Murphy2024}. The planet is thought to be spherical, with an estimated oblateness of $f=0.07^{+0.08}_{-0.03}$ (consistent with zero) and an upper limit of $f<0.23$ \citep{Dholakia2025}, where $f$ is defined as the difference between the planet's polar and projected equatorial radii\footnote{Note that since value is defined based on the planet's \textit{projected} equatorial radius, and is thus not an exact one-to-one comparison with the $f_1$ values simulated in Section \ref{sec:simdata}.}.  These predictions are based on analysis of the planet’s JWST light curve, which fit ellipsoidal and spherical models to the planet’s transit using \texttt{eclipsoid}, a semianalytic framework that models ellipsoidal occulters using spherical harmonics. We chose to model this planet for two reasons- first, because it is known to be spherical and thus acts as a valuable comparison to known oblate planets, and second, because it has published JWST NIRSpec photometry, which are ideal for shadow imaging due to their high data quality.

\begin{figure*}
\includegraphics[scale=0.3]{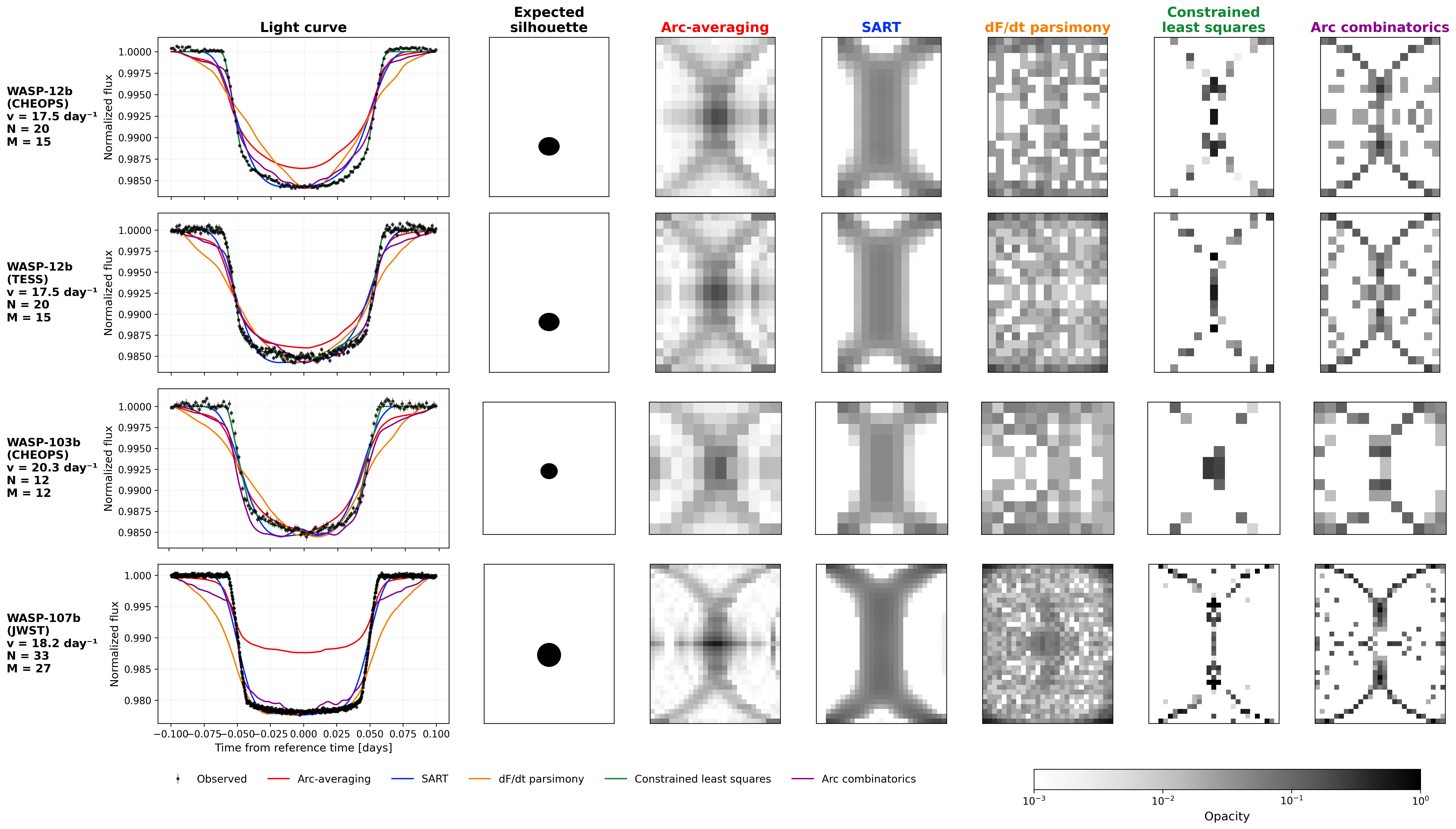}
    \caption{Results of five light curve inversion algorithms applied to four observed exoplanet transit light curves. WASP-12b and WASP-103b are known to be oblate, while WASP-107b is consistent with a spherical shape. The row labels identify the target planet, instrument, and pixel grid parameters (\(v\), \(N\), and \(M\)) used to initialize each algorithm. The leftmost column shows the observed light curve (black) and the best-fit model light curves predicted by each inversion algorithm (colors). The second column shows the expected projected planetary silhouette based on the planet's known parameters. The remaining five columns show the reconstructed opacity maps corresponding to the best-fit light curves from each algorithm. Opacity is displayed using a logarithmic color scale. Of the five inversion algorithms, constrained least squares produces the lowest RMS error when compared with the observed light curves.}
    \label{fig:1}
\end{figure*}

The JWST NIRSpec observations of WASP-107b were originally published in \citet{Sing2024}, which included wavelength-integrated time series photometry in addition to transmission spectra of the planet during transit. Due to the nature of these observations, we only obtained a single transit of the planet observed at 19-second cadence. Fortunately, however, the quality of the JWST photometry means that the light curve of WASP-107b has a higher S/N and cadence than that of WASP-12b and WASP-103b, even without phase-folding and binning. The final light curve for WASP-107b is shown in the bottom panel of Figure \ref{fig:1}. 

\subsection{Opacity Grid Parameters}\label{sec:opacity_grid}
Our EightBitTransit models require prior knowledge of the planet’s orbital velocity and stellar properties to determine the grid velocity and stellar limb darkening profile that are used to calculate the light curve for a given opacity grid. For each system, we assumed the grid velocity was equal to the planet’s orbital velocity (assuming circular orbits)\footnote{\citet{Bonomo2017} constrained the eccentricities of WASP-12b and WASP-103b to $<0.02$ and $<0.15$, respectively; \citet{YeeVissapragada2026} constrained WASP-107b's eccentricity to $e<0.052$.}, converted into units of $R_\star$/day. We used orbital properties reported in \citealt{Akinsanmi2024} (WASP-12b), \citealt{Barros2022} (WASP-103b) and \citealt{Wu2026} (WASP-107b) and set the grid velocities equal to the individual systems’ orbital velocities in units of $R_\star$/day.

We expect signatures of tidal deformations, and shape deformations in general, to be most prominent at transit ingress and egress where fractions of the transiting object's sillhouette block light from the stellar limb \citep[e.g., ][]{Akinsanmi2019, Cassese2024}. Thus, it is important that we accurately model the stellar limb darkening profile so that we can successfully disentangle the flux blocked by the transiting object to recover its shape. To do this, we first used the ExoTiC-LD package \citep{GrantWakeford2022} to estimate the true stellar limb darkening profile based on reported stellar parameters, instrument bandpass and throughput, and ATLAS stellar atmosphere models. Of the limb darkening profiles that EightBitTransit accommodates, we found that a nonlinear four-parameter model consistently agreed most with the limb darkening profiles predicted by ExoTiC-LD models. For ExoTiC-LD input star properties, we use the $T_{\rm eff}$, log$g$ and [M/H] values reported in \citet{Akinsanmi2024} for WASP-12b, \citet{Barros2022} for WASP-103b, and \citet{Howard2025} for WASP-107b.

Our opacity grid dimensions were constrained by the timescale of the transit $t_\mathrm{event}$, the cadence of the time series $t_\mathrm{cadence}$, the grid velocity $v$, and the typical photometric uncertainty of the phase-folded transit $\sigma$. Our choices of $N$ and $M$ satisfy all of the criteria detailed in Section 4.2 of \SK. In our case, the predominant limiting constraint comes from the fact that the maximum grid resolution is set by the finite time sampling of our light curve; the time a single pixel takes to go from fully outside to fully inside the star should not be smaller than the time between two successive flux observations. Quantitatively, this means that the number of pixels must not exceed the number of data points collected during the transit event:

\begin{equation}
NM \leq \frac{t_\mathrm{event}}{t_\mathrm{cadence}}.
\label{eq: grid_constraints}
\end{equation}

The remaining constraints limit the transit depth of an opaque pixel to be greater than the flux uncertainty, the grid width, $M$, to be sufficiently large such that the model time steps encompass $t_\mathrm{event}$, and $v$ to be fast enough that a single pixel can travel across the disk of the star within $t_\mathrm{event}$.The grid parameters $N$, $M$, and $v$ adopted for our observed targets are listed in Table~\ref{tab:transit_observations}. We also set the input reference time to $t_\mathrm{ref} = 0$, since each phase-folded light curve is centered on mid-transit. 

\subsection{Shadow Image Predictions}

We used EightBitTransit to recover opacity grid predictions using the aformentioned inversion algorithms for WASP-12b, WASP-103b, and WASP-107b with their corresponding grid parameters. Figure~\ref{fig:1} displays the opacity grids predicted by each inversion algorithm for each target. The best-fit light curves corresponding to each opacity grid are also shown in the left-hand panel, along with the observed light curve. As shown in this figure, the inversion algorithms in several cases produce light curves that do not agree well with the observed light curves. In particular, arc averaging and dF/dt parsimony have very poor fits. SART and arc combinatorics perform slightly better, while CLSQ has the lowest rms error for all four targets , with rms = 229.08 ppm (CHEOPS) and 540.53 ppm (TESS) for WASP-12b, 498.26 ppm for WASP-103b, and 223.93 ppm for WASP-107b.

The opacity grids show some common features across targets, but their structures differ substantially between algorithms. The CLSQ and arc combinatorics solutions generally contain diffuse, low-opacity arcs with regions of higher opacity near the center of the grid, reflecting the arc-degenerate nature of these solutions. Arc averaging instead produces opacity that is more strongly concentrated near the center of the grid, while SART primarily shows faint arcs without distinct opaque central regions. The dF/dt parsimony solutions are less structured with no clear shape predictions. In most cases, the reconstructed opacity distributions are broadly consistent with point-like sources, although this is less apparent for arc combinatorics. However, the corresponding model light curves do not reproduce the observed data particularly well, limiting the reliability of our recovered shadow image predictions.

The CLSQ opacity grids for WASP-12b are particularly unusual, with three separate opaque regions aligned vertically near the center. Since the symmetry of the opaque points above and below the midplane are flip-degenerate with opaque pixels being concentrated either above or below the midplane, we hypothesize that this structure due to WASP-12b's non-zero impact parameter \citep[$b$=0.369; see][]{Akinsanmi2019}. More generally, the unexpected structures that appear in the shadow images are difficult to interpret because of complications in the data and limitations of the underlying model assumptions, which we discuss further in Section \ref{sec:discussion}. In particular, EightBitTransit does not provide uncertainties for individual grid-pixel opacities, making it difficult to visualize the full range of equally plausible degenerate solutions.

\section{Shadow Image Predictions with Simulated Data}\label{sec:simdata}

\subsection{Simulations Overview}
\label{sec:sim_overview}

To supplement our analysis of real transit observations, we simulated a grid of oblate planet transits using \texttt{squishyplanet}, which generates transit light curves for tidally distorted planets using triaxial ellisoids to model the planets' three-dimensional shape \citep{Cassese2024}. The shape of a planet in \texttt{squishyplanet} is parameterized by $f_1$ and $f_2$, which describe deformations along the planet's polar and equatorial axes, respectively. Quantitatively, in a coordinate system that defines the {\it xy} plane as the planet's orbital plane and the {z} axis as the planet's polar axis, the triaxial ellipsoid is described as:

\begin{equation}\label{eq:squishyplanet}
\frac{x^2}{r^2} + \frac{y^2}{r^2(1-f_2^2)} + \frac{z^2}{r^2(1-f_1^2)} = 1
\end{equation}
where $r$ represents the radius of the spheroid in the event of zero flattening, $f_1$ is the fractional difference between the planet's polar and equatorial radii, and $f_2$ is the fractional difference between the planet's two equatorial radii. For the purposes of this analysis, we also define an area-equivalent radius, $r_{\rm area}$, to characterize the overall size of each simulated planet such that the corresponding transit depth is approximately $\delta = r_{\rm area}^2$.

We simulate planets orbiting a representative Sun-like star with $R_\star = R_\odot$, a semi-major axis $a=3R_\odot$, and an orbital period $P=1$ day. This corresponds to a projected orbital velocity of $v = 18.8\,R_\star\,{\rm day}^{-1}$. Because EightBitTransit's formalism assumes that the object's shape is constant throughout transit (Section \ref{sec:eightbittransit}), we do not model the time-dependent shape changes imposed by tidal locking in our simulations, however, we discuss the consequences of this modeling choice further in Section \ref{sec:model_assumptions}. Because \texttt{squishyplanet} does not accommodate the nonlinear four-parameter limb-darkening law used in our EightBitTransit analysis, we instead model the simulated light curves using a 14th-order polynomial limb-darkening profile. This approximation agrees with both the ExoTiC-LD prediction and the nonlinear four-parameter model used by EightBitTransit to within $\lesssim 3\%$.

\begin{figure*}
\includegraphics[scale=0.4]{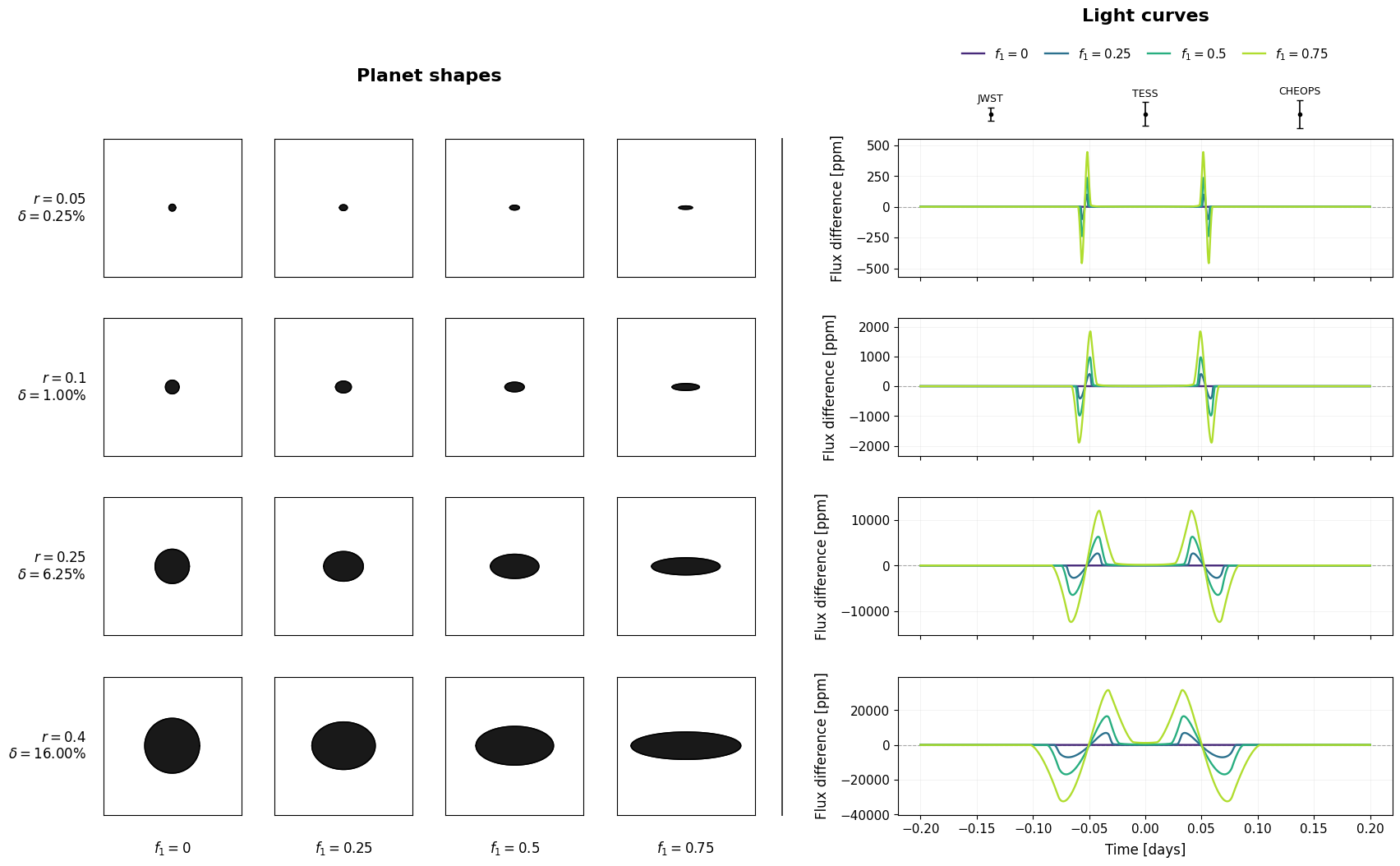}
    \caption{Grid of planets simulated and illustrated with {\tt squishyplanet} for a range of transit depths $\delta$ and oblateness values $f_1$, using JWST-like Gaussian noise and limb darkening. All planets are modeled orbiting an R=1$R_\odot$ start with a $P=1$\,day orbit. The example shown is for a plant observed with JWST-like limb darkening, but we overplot injected errors for TESS and CHEOPS as well for reference. The left columns illustrate the shapes of these planets as seen at mid-transit. In the right column, at each transit depth, the difference between each oblate light curve and the spherical light curve ($f_1 = 0$) are shown. The greatest deviations in the light curve from the spherical prediction are during ingress and egress. Noise obscures these deviations in the small $\delta$ case.}
    \label{fig:2}
\end{figure*}

Figure~\ref{fig:2} illustrates the grid of simulated planet shapes and their corresponding light curves. We varied two parameters: the $r_{\rm area}$, or equivalently the transit depth, and $f_1$. The simulations span $r_{\rm area}= 0.05-0.4$ (corresponding transit depth $\delta=0.25\%-16\%$) and $f_1=0-0.75$, producing a $4\times4$ grid of injected planet shapes. The upper limit on $r_{\rm area}$ is set in part by the dimensions of the EightBitTransit opacity grid: for sufficiently large and highly deformed planets, the longest semi-axis can exceed $1R_\star$ and extend beyond the region  represented by the grid. For simplicity, we varied only $f_1$ while holding $f_2=0$. This choice allows us to isolate deformation along the primary axis on which WASP-12b and WASP-103b are expected to depart from spherical symmetry. For comparison, we calculate $f_1=0.19$ and $f_2=0.06$ for WASP-12b and $f_1=0.11$ and $f_2=0.03$ for WASP-103b based on ellipsoidal axis measurements reported in \citet{Akinsanmi2024} and \citep{Southworth2015}, respectively. Table \ref{tab:simulations} summarizes the fixed and varied parameters used in the simulations.

\begin{deluxetable}{lcccc}[H]
\centering
\tabletypesize{\small}
\tablewidth{0.75pc}
\tablecaption{\\Simulation Grid Overview}
\tablehead{\colhead{Model Parameter}\hspace{0.6cm} & \colhead{Value(s)}\hspace{0.4cm}}
\startdata
Host Mass $M_\star$ & 1\,$M_\odot$ \\
Planet Period ($P$) & 1\,day \\
Grid velocity ($v$)& 18.8\,$R_\star/{\rm day}$ \\
Area-equivalent radius ($r_{\rm area}$) & 0.05, 0.1, 0.25, 0.4\,$R_\star$\\
Transit Depth ($\delta$) & 0.25, 1.0, 6.25, 16.0\,$\%$\\
Oblateness Flattening Term ($f_1$) & 0.0, 0.25, 0.5, 0.75\\
\enddata
\label{tab:simulations}
\tablecomments{This table describes fixed and varied parameters for a single grid of {\tt squishyplanet} simulations. We simulated three separate grids to represent our TESS, CHEOPS, and JWST observations, 
varying the cadence, stellar limb darkening, and grid dimensions $N\times M$ according to the instrument.}
\end{deluxetable}

For each injected planet, we generated a grid of synthetic observations representative of TESS, CHEOPS, and JWST transit light curves. We sampled the simulated light curves using the cadence of the corresponding real observations and adopt the same EightBitTransit grid dimensions used for each real dataset listed in Table~\ref{tab:observations}. To simulate flux measurement uncertainties, we added Gaussian noise with a standard deviation equal to the median uncertainty of the binned observations for the corresponding instrument (300, 360, and 171 ppm for TESS, CHEOPS and JWST, respectively.). In the EightBitTransit inversions, we adopt a nonlinear four-parameter limb-darkening law calculated using the same procedure described in Section \ref{sec:opacity_grid}, assuming a Sun-like star with $T_{\rm eff}=5772$ K, $\log g=4.44$, and ${\rm [M/H]}=0$. Thus, the simulated observations reproduce the cadence, photometric precision, limb darkening, and inversion setup of our real TESS, CHEOPS, and JWST observations while varying the ``ground truth" geometry of the transiting object.

\subsection{Shadow Image Predictions}
\begin{figure*}
\includegraphics[scale=0.35]{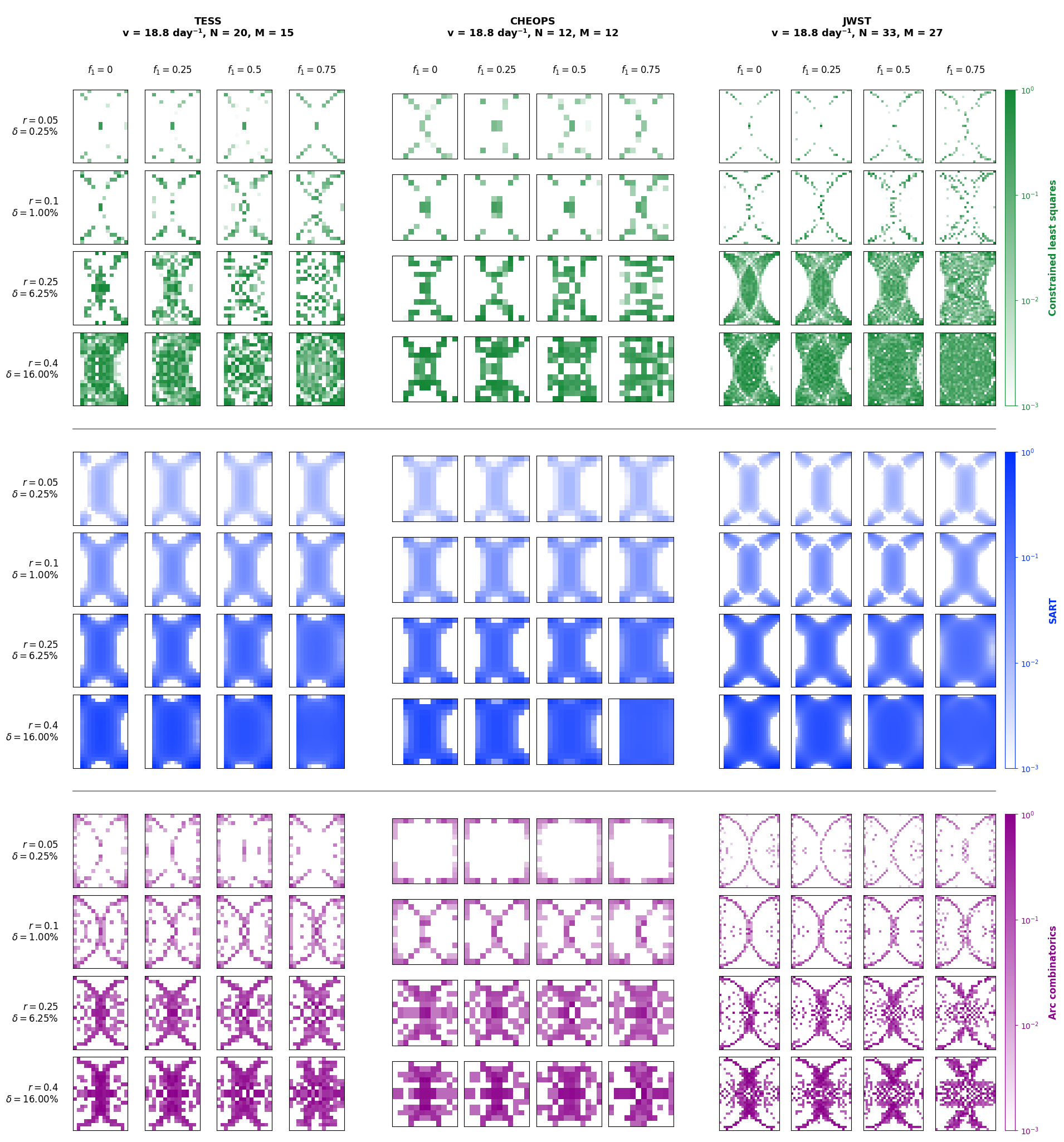}
    \caption{Shadow images recovered from simulated transit light curves using three inversion algorithms: constrained least squares (CLSQ), SART, and arc combinatorics. Results are shown for TESS, CHEOPS, and JWST simulations across four area-equivalent radii (0.05, 0.10, 0.25, and 0.40 stellar radii) and four flattening values ($f_1$ = 0, 0.25, 0.50, and 0.75). Colors distinguish the three inversion algorithms. CLSQ generally produces intersecting arcs with increasingly concentrated central opacity for larger injected planets, while increasing oblateness tends to broaden the central opacity distribution horizontally. SART produces fainter, more diffuse arc-like structures with relatively little high-opacity concentration near the grid center. Arc combinatorics produces thin, intersecting arcs and increasingly broad horizontal structures for more oblate injections. The higher-resolution JWST reconstructions reveal finer features, while the CHEOPS reconstructions appear comparatively blocky. Although the recovered opacity distributions change with planet size and flattening, none of the three algorithms consistently reproduces the true injected planet silhouettes.}
    \label{fig:3}
\end{figure*}

Figure~\ref{fig:3} shows the shadow images recovered with arc combinatorics, CLSQ, and SART inversion algoritms for our grids of simulated TESS, CHEOPS, and JWST light curves\footnote{We also experimented with $dF/dt$ parsimony and arc averaging inversion algorithms, however, we found that these methods consistently produced poorer fits to the injected light curves (rms error $\gtrsim 2000$ppm), thus we excluded them from the remainder of our analysis.}. The appearance of the reconstructed image depends strongly on the inversion algorithm. Arc combinatorics primarily produces thin, intersecting arcs that form X- or hourglass-like patterns. CLSQ also produces intersecting arcs but generally concentrates more opacity near the grid center, particularly for the larger injected planets. SART produces substantially fainter opacity distributions, dominated by diffuse arcs with relatively little high-opacity structure at the grid center. These differences demonstrate that the morphology of an individual reconstructed shadow image depends substantially on the choice of inversion method, even when the algorithms are applied to the same injected planet.

For the smallest simulated planets, the recovered images are consistent with the arc-degenerate solutions expected for a point-like occulting source. We find no clear distinction between spherical and oblate injections for $r_{\rm area}\lesssim0.1$ across the three algorithms. At these sizes, the planet occupies only a small number of pixels in the opacity grid, and changes in $f_1$ produce little discernible change in the reconstruction. This result is consistent with our analysis of the real observations: for cases where the planet is unresolved in the opacity grid (i.e., occupying $<1$\,pixel), we don't expect to detect any oblate morphology.

For larger injected planets, the reconstructed images deviate from point source-degenerate arcs with increasing $f_1$, but they still do not recover the true injected planet shapes. These trends become most apparent for $\delta\gtrsim6.25\%$ ($r_{\rm area}\gtrsim0.25$). In the arc-combinatorics reconstructions, increasing transit depth strengthens the intersecting arcs and their central intersections, while increasing $f_1$ tends to redistribute opacity from a narrow central structure toward a broader horizontal region. The CLSQ reconstructions similarly develop stronger central opacity with increasing planet size, with this region spreading horizontally for more oblate injections. SART shows much fainter versions of these trends: increasing transit depth strengthens the arcs, while the most oblate injections produce broader, smoothly varying opacity near the grid center. Although these changes indicate that the inversion recovers some information about the changing geometry of the transiting object, the resulting structures do not resemble the true silhouettes of the injected planets illustrated in Figure \ref{fig:2}. We therefore do not identify a clear threshold above which EightBitTransit directly detects an oblateness signature in our simulated data.

Comparisons of our results across different instruments suggest that we are not only limited by photometric precision and grid resolution. The JWST simulations use higher-quality data and higher-resolution opacity grids, and their reconstructions generally reveal finer and more sharply defined structures than the TESS and CHEOPS simulations. However, the JWST shadow images are not correspondingly more representative of the injected planet shapes. While the higher pixel resolution of TESS and JWST more clearly resolves the arc-like features in the shadow images, none of the three datasets consistently recovers the true injected shadow images. The persistence of this behavior even in the high quality JWST simulations suggests that our EightBitTransit reconstruction is limited not only by observational precision or spatial resolution, but also by the intrinsic degeneracies of the shadow-imaging problem and assumptions in the underlying model. We discuss these limitations further in Section~\ref{sec:discussion}.

\section{Shadow Imaging Challenges and Considerations}
\label{sec:discussion}

\subsection{Data Quality and Processing}
\label{sec:data_quality}
As shown in Equation \ref{eq: grid_constraints}, the shape information contained in a particular light curve is largely limited by the time sampling of the transit signal, where finer time sampling (i.e., smaller $t_{\rm cadence}$) allows for higher pixel resolution in our model opacity grid. Of the light curves we model in our analysis, the JWST light curve of WASP-107b has the finest time sampling ($t_{\rm cadence}$=19\,seconds) and corresponding 27$\times$33 opacity grid resolution, while TESS and CHEOPS are limited to lower grid resolution. We also note that this resolution corresponds to a grid that spans the full diameter of the host star; since the planet is much smaller, only a fraction of these pixels will be delegated to describing the planet shape. Indeed, in the case of WASP-107b, a transit depth of 2\% corresponds to flux contributions from $\approx18$ fully opaque pixels. Tidal shape distortions will produce even smaller deviations, with signatures of $\sim100$\,ppm corresponding to only a fraction of a pixel. For ellipsoidal objects with the oblateness parameterization described in Section \ref{sec:sim_overview}, we expect shadow images of spheres and oblate spheroids in an $N=20$ pixel grid to differ meaningfully meaningfully when $f_1>0.2$ for objects with $r\sim R_\star$ and $f_1\gtrsim0.5$ for objects with transit depth $\delta\approx1$\% (see the Appendix\,\ref{appendix:min_f1} for a detailed derivation of these limits as a function of grid resolution). As such, we hypothesize that grid resolution is the primary limiting factor in our ability to recover accurate shadow images of WASP-12b and WASP-103b.

While allowing for fractional opacity values may enable detection of sub-pixel flux variations, these time sampling effects limit the information content present in the data themselves, and therefore cannot be addressed by data processing methods upstream. Instead, they may be addressed by future missions that observe targets at higher cadences that increase the allowed pixel grid resolution of the shadow images in question. This would require a significant increase in cadence compared to missions like Kepler and TESS- for example, a Jupiter-sized planet with a $\sim0.1$day transit duration requires $\approx$1-second cadence to resolve a 100\,ppm signature to within a full pixel. In the absence of these data improvements, detecting non-spherical objects is more promising for much larger objects (i.e., $r\sim R_\star$) where deviations from spheroids are detectable with grid resolutions of $N\sim20$.

Photometric time series data may contain correlated noise from instrumental effects and stellar variability which can in turn affect the morphology of the transit light curve \citep[see][]{Lendl2020, Howard2023, Davenport2016}. In analyses that fit analytical models to light curves, instrumental affects can be fit simultaneously with the transit model to account for these effects \citep[e.g., ][]{Akinsanmi2024, Barros2022}. With shadow imaging, accounting for instrumental noise is less straightforward within EightBitTransit’s existing framework. Beyond this, in the stellar variability scenario, flares and activity cycles for particular star are typically not as well-understood as the instrumental systematics. For these reasons, correlated noise may be a source of false positive detections of non-spherical transiting objects. Properly accounting for instrumental noise sources and ruling out stellar variability is thus required for bona fide detections of non-spherical transiting objects.

Beyond this, we are limited by a number of post-processing factors that, if not properly accounted for, can smear out the signal  at ingress and egress where most of the shape information is contained. In particular, when working with phase-folded light curves, improper accounting for transit timing variations (TTVs) can smear out the ingress and egress of the phase-folded light curve, and has been shown to have significantly affect orbital eccentricity estimates as a consequence \citep[see][]{Kipping2014, VanEylen2015, Gilbert2025}. As a proof-of-concept, we calculated the difference between our binned, phase-folded WASP-12b light curves assuming a constant period versus accounting for TTVs and found that they differ by as much as $\sim$1500\,ppm at the signal ingress and egress. Even in the absence of significant, documented TTVs, orbital period measurement uncertainties can propagate in phase-folding, especially in signals with large observing baselines \citep{Valizadegan2025}, producing similar smearing effects. It has also been shown that binning transit light curves to longer cadence can cause the ingress and egress to smear and appear longer, particularly as binned cadence exceeds $\gtrsim5$\,minutes \citep{Kipping2010}. While these morphological distortions are mitigated in our analysis by individual reported transit times and $<2$\,minute cadence in our binned light curves, these data quality considerations are necessary both for shadow imaging of individual objects and developing a generalizable tool to analyze larger samples of light curves.

\subsection{Model Assumptions}
\label{sec:model_assumptions}
\begin{figure*}
\includegraphics[scale=0.4]{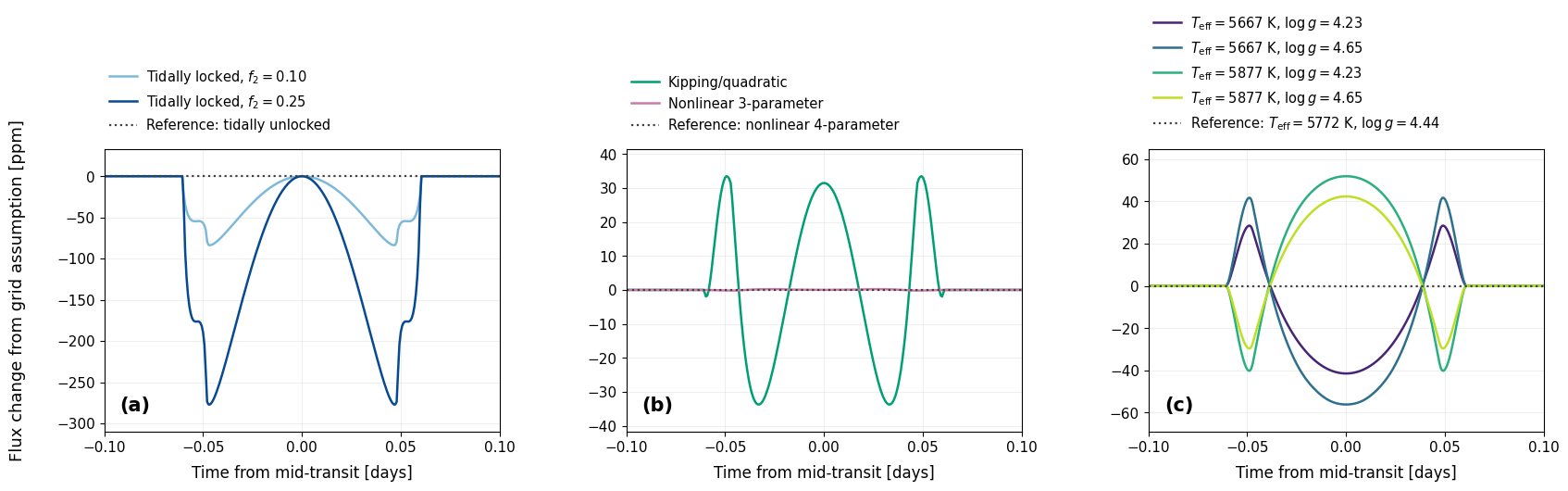}
    \caption{Illustration of errors introduced when EightBitTransit’s model assumptions are violated. We plot the difference between {\tt squishyplanet} light curves with a reference light curve from our simulated grid (f1=0.25, $\delta$=1$\%$), which is assumed to have a constant projected shape throughout transit, a non-linear 4-parameter limb darkening model and a Sun-like host-star. Panel (a): For a tidally locked ellipsoidal planet with non-zero $f_2$, the planet shape changes throughout transit, affecting the signal most at ingress and egress. Panel (b): Choice of limb darkening law affects the predicted light curve throughout the planet transit. Panel (c): For a non-linear 4-parameter limb darkening law, varying host star $T_{\rm eff}$ log$g$ within typical uncertainties of $\pm$ 105K and $\pm$ 0.21dex changes the predicted transit light curve throughout the planet transit. For our reference system, incorrect assumptions can introduce $\sim$30-250ppm errors in the model light curve, which is comparable in amplitude to the signature of the planet’s oblateness.}
    \label{fig:discussion_figure}
\end{figure*}

Our EightBitTransit model assumes a constant projected shape across the full transit, which is an approximation since the projected shape can change as a function of phase. The degree to which this approximation is accurate depends on the transiting object’s orbital period, rotation period, and shape. For example, tidally locked planets with different equatorial radii (i.e., large $f_2$ flattening term) undergo significant projected shape changes during transit. To illustrate the effect this can have on the transit light curve, we selected a test case from our simulated grid (transit depth=1$\%$, f1=0.25) and investigated how the light curve changes when the planet is assumed to be tidally locked, with varying values of $f_2$. Results can be seen in panel (a) of Figure~\ref{fig:discussion_figure}, which shows difference light curves for various test cases from {\tt squishyplanet} with our grid test case. While ellipsoidal properties for WASP-12b and WASP-103b are consistent with larger $f_1$ values and small ($<$0.1) $f_2$ values \citep[see][]{Akinsanmi2024, Southworth2015}, this may be an issue when generalizing these methods to image more systems. Additionally, light curves of tidally locked planets can also exhibit asymmetries due to rotation of the planet’s illuminated dayside with respect to the observer (as is the case for WASP-121b, see \citealt{Gapp2026}), which is also not accounted for in models that assume a constant opacity grid throughout transit. 

Shadow imaging also requires an accurate model of the stellar limb darkening. However, limb darkening models are functionally an approximation of the stellar intensity profile, and typically disagree with models of stellar intensity at the edges of the star. These edge effects become important for determining the transit ingress and egress morphology, and in turn the predicted shadow image. Thus, choosing an accurate limb darkening model is critical. For our analysis, we chose the 4-parameter limb darkening model, which showed the most agreement with ExoTiC-LD stellar intensity profiles among the models available in EightBitTransit, although there was still $\sim$1-2\% disagreement near the edge of the star (r=0.97). This may be limiting our ability to predict accurate shadow images, and can be worse for limb darkening models that are less accurate at the edges. To illustrate the uncertainty introduced by the choice of limb darkening model, we plot the difference between our grid test case and light curves with different limb darkening laws but otherwise identical planet and star properties. We see that the choice in limb darkening laws can produce deviations of $\sim40$\,ppm at transit ingress and egress. 

Limb darkening models also depend on the host star $T_{\rm eff}$, log$g$, and metallicity, and therefore inherent uncertainties in star properties that propagate through to the model light curve and predicted shadow image. Panel (c) of Figure \ref{fig:discussion_figure} illustrates this effect. For a star with typical WASP-12b-like TESS catalog uncertainties of 105\,K for $T_{\rm eff}$ and 0.21\,dex for log$g$ \citep[see][]{Stassun2019}, light curves that assume a non-linear 4-parameter model consistent with measured stellar properties can differ from one another by $\approx$50\,ppm. It is therefore it is possible that our shadow imaging abilities are limited in part by the accuracy of our stellar parameters and limb darkening model. 

Table \ref{tab:model_uncertainty} lists the amplitudes of the various sources of uncertainty illustrated in Figure \ref{fig:discussion_figure}. In all three cases, the model assumptions can produce errors in the light curves that are within an order of magnitude of the $\sim$970 ppm signatures of oblateness that we aim to detect. Additionally, this modeling framework assumes that the object is well-described by a 2D opacity grid that transits the host star with a fixes velocity. While this assumption is accurate for the single-transiting, Jupiter-sized objects that we model in our analysis, this is not always the case. For example, exocomets with long tails trace the curvature of their orbits and are not well-described by a 2D opacity grid \citep[see for example][]{Hon2025}. Additionally, the assumption that the grid moves at a single, fixed velocity is broken by objects in eccentric orbits, or systems with simultaneous occulters at different orbital velocities (e.g., multi-planet systems, potential Dyson swarms).

\subsection{Algorithmic Limitations}

Even without limitations from data processing and model assumptions, we see in our experiments with simulated data that the shadow image predictions do not match the shapes determined from analytic models. Because the image predictions frequently show arcs that are degenerate with point sources, we hypothesize that the currently available algorithms are limited by either the degeneracies inherent to the problem, their ability to explore and account for these degeneracies, or both.

\begin{deluxetable}{lcccc}
\centering
\tabletypesize{\small}
\tablewidth{0.4pc}
\tablecaption{\\Model Sources of Uncertainty}
\tablehead{\colhead{Effect on Model Lightcurve}\hspace{0.6cm} & \colhead{Amplitude$^{\dagger}$(ppm)}\hspace{0.3cm}}
\startdata
Planet oblateness signature* & 970 ppm \\
Uncertainty from constant shape assumption & 277.03 ppm \\
Propagated uncertainty in host star properties & 56.11 ppm \\
Uncertainty from limb darkening model choice & 33.72 ppm \\
\enddata
\label{tab:model_uncertainty}
\tablecomments{
\\$^*$Calculated as the largest difference between the oblate planet’s light curve and that of a spherical planet with the same transit depth.\\
$^{\dagger}$These estimates are for the test case simulated in Figure \ref{fig:discussion_figure}, with $\delta=1\%$, $f_1$=0.25. Results may vary for models with different shapes, star properties, and limb darkening model choices.}
\end{deluxetable}

The systems we model in this analysis are subject to degeneracies that exist specifically when modeling tidally deformed planets. As shown in \citet{Dholakia2025}, planet oblateness and obliquity are strongly degenerate, unless the impact parameter is $\gtrsim0.5$. Additionally, all transiting objects are subject to stretch, flip and arc degeneracies outlined in Section \ref{sec:eightbittransit} (and in more detail in \SK). Fortunately, because the orbits of the planets in this analysis are known, we can fix the grid velocities to the planets’ true orbital velocities and eliminate solutions that are stretch-degenerate with the objects’ true shadow images. Still, for every predicted shadow image there exists numerous flip- and arc-degenerate solutions that produce identical light curves, and cannot be ruled out by the data alone. 

The fact that shadow image predictions are subject to so many degeneracies means that we are prone to predicting less physically plausible scenarios, even when more plausible scenarios exist. We see this in the cases of WASP-103b, WASP-107b, and several planets in our simulated grid. We know from the arc degeneracy that for these objects, a single opaque shape and a pair of arcs produce equally reasonable light curves, but EightBitTransit consistently predicts the less plausible arc scenario. Similarly, for WASP-12b, we see two opaque points mirrored both above and below the midplane. The flip degeneracy tells us that this is equivalent to a single point either above or below the midplane (i.e., a single point with a non-zero impact parameter), yet the algorithm predicts the equally allowed but less plausible scenario of multiple mirrored points. While these examples are relatively straightforward to interpret, this isn’t the case for our simulated ellipsoids, which produce shadow images that differ from those of true point sources while still showing arc-like features.

Complications from degeneracies are exacerbated by the fact that existing frameworks do not estimate uncertainties on the opacity grid pixel values. With estimated pixel uncertainties, one could examine the distribution of shadow images that are consistent with a particular light curve and select the most physically plausible scenarios. In the absence of uncertainty measurements, it is difficult to interpret whether there exists a physically plausible scenario that can explain the data as well as the less realistic prediction, or if recovering the true shadow image is entirely infeasible within the limitations of the data and underlying degeneracies. In the absence of shadow image predictions that exactly match our expectations from independent analysis, all of these factors limit our ability to interpret shadow image predictions and comment on the feasibility of physically meaningful shadow imaging with the data at hand.

\subsection{Future Directions}
Fortunately, a number of challenges outlines in the previous section may be addressed in the near future. In particular, more transit observations with JWST will allow for higher grid resolutions than transits from TESS and CHEOPS, and single-transit observations can be used to remove uncertainties introduced from phase-folding to inaccurate periods. Careful methods to phase-fold according to individually calculated transit times (see for example phase-folding methods in \citealt{Gilbert2025}) will also increase the number of targets with phase curves amenable to shadow imaging.

Solving for the opacity grid of a particular light curve with neural networks rather than numerical solvers may mitigate some of the degeneracies outlines here (see for example Khaire et al., in preparation). These neural networks would be trained on simulated light curves and their corresponding shadow images to infer images from observed light curves. If we exclude less physically plausible shapes from these training data (for example, excluding point source-degenerate arcs), or apply physically motivated constraints to training images (i.e., assuming solid objects by requiring all pixels be opaque, and requiring each opaque pixel to be adjacent to at least one other opaque pixel), we may be able to steer neural networks towards more viable image predictions. However, one must be wary of making strong assumptions about the objects’ shape and in turn excluding viable solutions from the training data.

To ensure interpretability in results, a neural network framework will need to properly account for any remaining degeneracies by reporting uncertainties in their image predictions, or in other words, a distribution of possible images that are consistent with a given light curve. Additionally, it will need to sufficiently account for uncertainties introduced by the model used to generate its training data (see Section \ref{sec:model_assumptions}), otherwise its image predictions will inherit these uncertainties. For example, if limb darkening isn’t adequately accounted for, a neural network might find several solutions that fit the data equally well, but with limb darkening parameters that are not reflective of the true star properties. To address this, the model will either need to be fine-tuned to model individual systems (i.e., grid velocity, limb darkening parameters, transit depth, etc. are fixed), or the light curves’ dependency on these parameters will need to be carefully accounted for in a generalizable model. Once all of these steps are taken to mitigate degenerate solutions and provide uncertainty estimates, we can use the distributions of predicted shapes to assess whether we are still limited by degeneracies inherent to reconstructing a 2D image from a 1D signal. If, at this point, only a small number of viable solutions exist for a given light curve, this will illuminate a path towards using shadow imaging as a means of detecting and characterizing non-spherical transiting objects. 

\section{Conclusion} \label{sec:conclusion}

This paper outlines experiments we performed to test whether shadow imaging can recover the shapes of tidally distorted planets, whose shapes have been independently constrained by analytic models. We used EightBitTransit to model transit light curves from TESS, CHEOPS, and JWST of two oblate planets (WASP-12b and WASP-103b) and one spherical planet (WASP-107b). The reconstructions for these real targets were dominated by arc- and point-like solutions that did not clearly distinguish the oblate planets from the spherical one. Constrained least squares fit the light curves best for WASP-12b, WASP-103b, and WASP-107b, respectively but still returned structures consistent with the flip and arc degeneracies described in \SK. 

We supplemented our analysis with injection/recovery experiments over a range of planet sizes and oblateness values, adding realistic noise and cadence for each instrument. Our experiments with simulated data were designed to uncover a detection limit, or combination of planet size and oblateness above which planetary shape distortions are recoverable. Surprisingly, we found that EightBitTransit's numerical approach did not recover the injected shapes even for the largest, most oblate cases. These simulations provide useful context for interpreting our shadow imaging results- for small injected planets, the planet occupies only a few pixels and the reconstructions were indistinguishable across $f_1$ values. For large injected planets, the reconstructions responded to changes in oblateness but never resembled the injected silhouettes. These scenarios encapsulate the most extreme cases, and the failure to recover shapes at both ends highlights the challenges of shadow imaging and the strong degeneracies that limit our analysis even in the event of high photometric precision and finer grid resolution. 

We hypothesize that shadow imaging experiments are limited by factors in three categories. The first is data limitations, which includes finite time sampling and inaccurate accounting for correlated noise and transit timing variations, which can introduce errors in the light curve and limit the resolution of the images. The second category is model assumptions, which includes the choice of limb darkening law, the choice of stellar parameters, and the assumption of a constant projected shape and single grid velocity, which together can produce errors comparable to the planet oblateness signature. The third category is algorithmic limitations, where the lack of uncertainty measurements from numerical methods explored in this analysis make it difficult to interpret results and properly account for degenerate solutions.

While improvements from sophisticated methods like neural networks may address some of these issues, we emphasize that future studies to perform shadow imaging on transit data should consider these factors carefully when designing experiments and interpreting results. These lessons have applications that extend beyond tidally distorted planets, and can apply more generally to the problem of inferring 2D shapes from 1D transit data. In particular, while candidate megastructures would likely produce much deeper transit signals than the shape distortions we imaged with real data, shadow imaging of these objects will still be subject to the flip, arc, and stretch degeneracies and to the same modeling assumptions that limit our analysis. Thus, resolving these issues is a prerequisite for developing a generalized tool to identify and characterize non-spherical transiting objects with shadow imaging. 

\section{Acknowledgments}

GP was funded as a participant in the Berkeley SETI Research Center Research Experience for Undergraduates Site, supported by the National Science Foundation under Grant No.~2547394. Breakthrough Listen is managed by the Breakthrough Initiatives, sponsored by the Breakthrough Prize Foundation. IA is supported by the John Davie postdoctoral fellowship at SETI Institute. IA would like to thank Gongjie Li, Ann Marie Cody, Daniel Giles, Erik Petigura, Vikram Khaire, and Gitika Shukla for their helpful insights on the analysis and scientific directions of this paper.  

{\it Software}: EightBitTransit \citep{SandfordKipping2019}, BATMAN \citep{Kreidberg2015}, {\tt squishyplanet} \citep{Cassese2024software}, lightkurve \citep{LightkurveCollaboration2018} numpy \citep{VanderWalt2011}, matplotlib \citep{Hunter2007},
scipy \citep{Jones2001}, pandas \citep{McKinney2010}

\appendix
\section{Minimum detectable oblateness at a given shadow imaging grid resolution}\label{appendix:min_f1}

Let $r$ be the radius of a transiting sphere. The projected area of this transiting sphere is $\pi r^2$, and the associated transit depth is 
\begin{equation}
    \delta = \frac{r^2}{R_*^2} = r^2,
\end{equation}

since we have taken $R_* = 1$.

Now consider a transiting oblate spheroid, parametrized by a flattening parameter $f_1$:

\begin{equation}
    f_1 = \frac{r_e - r_p}{r_p},
\label{eq:f1}
\end{equation}

where $r_e$ and $r_p$ are the equatorial and polar radii of the spheroid ($r_e > r_p$); $f_1 = 0$ reduces to the spherical case. Assume the oblate spheroid has the same transit depth $\delta$ as the original sphere,
\begin{equation}
    \delta = r^2 = r_e r_p.
\end{equation}

If we were to represent the sphere and the oblate spheroid as shadow images at a grid resolution $N$, with associated pixel width $2/N$, what would be the minimum oblateness at which the two shadow images would meaningfully differ? Or, conversely, what is the minimum grid resolution at which we can tell apart a sphere and an oblate spheroid of flattening $f_1$ with the same transit depth?

We consider the two shadow images to be detectably different if either the equatorial radius $r_e$ or polar radius $r_p$ of the spheroid differs from the radius of the sphere $r$ by more than half a pixel width, such that the ``center of opacity'' of at least one pixel has measurably changed; either
\begin{equation}
    r_e - r \geq \frac{w}{2}
\label{eq:condition1}
\end{equation}
or
\begin{equation}
    r - r_p \geq \frac{w}{2}.
\label{eq:condition2}
\end{equation}

For Equation~\ref{eq:condition1} to be satisfied, we can take $r_e = r + w/2$ and $r_p = \frac{\delta}{r + w/2}$, and substitute these into Equation~\ref{eq:f1} to find
\begin{equation}
f_{1,\ \mathrm{min, r_e}} = 1 - \left( \frac{r}{r + w/2}\right)^2.
\label{eq:f1min_condition1}    
\end{equation}

Alternatively, for Equation~\ref{eq:condition2} to be satisfied, we can take $r_p = r - w/2$, $r_e = \frac{\delta}{r - w/2}$, and calculate
\begin{equation}
f_{1,\ \mathrm{min, r_p}} = \frac{w}{r}\left( 1 - \frac{w}{4r}\right).
\label{eq:f1min_condition2}    
\end{equation}

\begin{figure*}
\begin{center}
\includegraphics[width=0.75\textwidth]{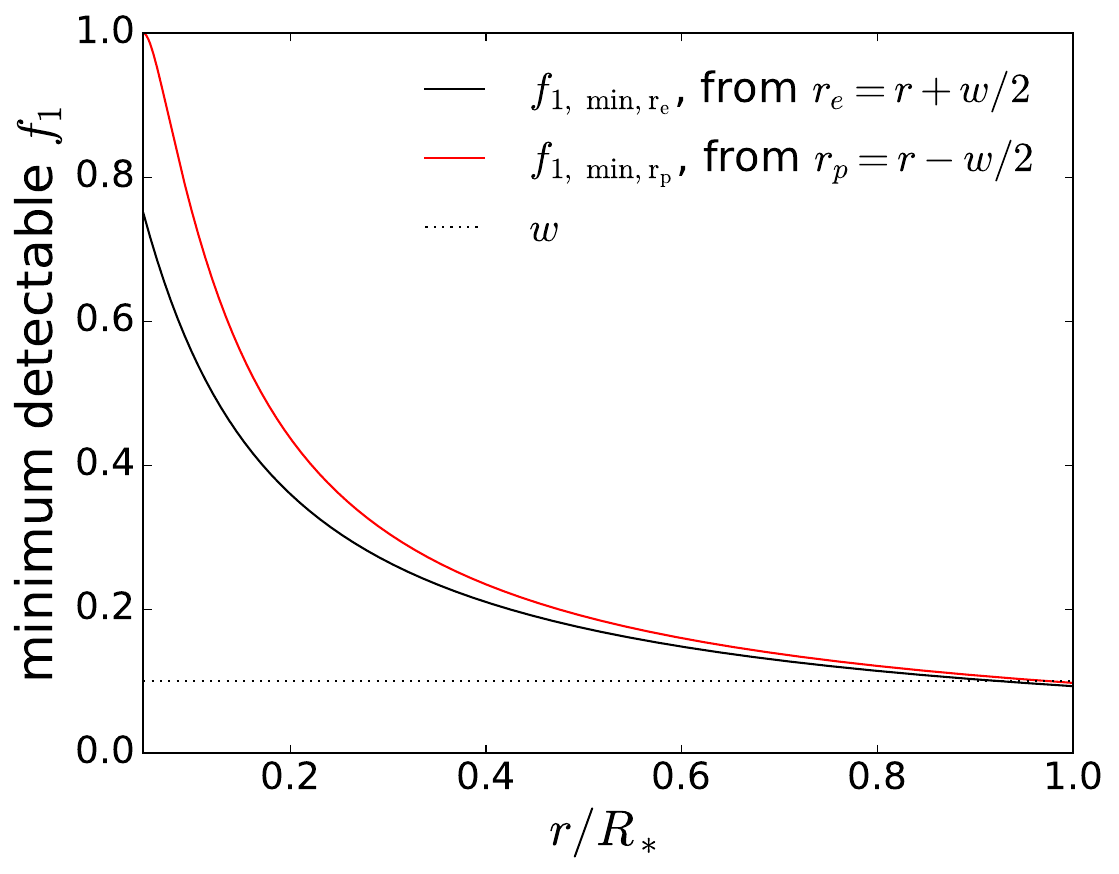}
\caption{$f_{1,\ \mathrm{min, r_e}}$ and $f_{1,\ \mathrm{min, r_p}}$ as a function of sphere radius $r$ for a grid resolution of $N=20,\ w=0.1$. $f_{1,\ \mathrm{min, r_e}}$ is always smaller than $f_{1,\ \mathrm{min, r_p}}$. To first order, both tend to $w$ as $r \rightarrow 1$, $w \rightarrow 0$, such that $w$ constitutes an approximate lower limit on detectable $f_1$ regardless of the transiting object's size relative to the star.}
\label{fig:exampleN=20}
\end{center}
\end{figure*}

In Figure~\ref{fig:exampleN=20}, we plot both choices as a function of $r/R_*$ for an example grid resolution $N = 20,\ w = 0.1$. For a (minimally) sufficient pixel grid resolution, where $w/2 \leq r$, $f_{1,\ \mathrm{min, r_e}}$ is always a lower minimum than $f_{1,\ \mathrm{min, r_p}}$. To first order, both tend to $w$ as $r \rightarrow 1$, $w \rightarrow 0$. Consequently, at a given pixel resolution $w$ and approximate planet radius $r = \sqrt{\delta}$, the minimum detectable oblateness in a shadow image is given by $f_{1,\ \mathrm{min, r_e}}(r)$,and the approximate \textit{overall} lower limit on detectable oblateness for a given pixel scale $w$ is itself $w$. 

\bibliography{references.bib}

@ARTICLE{Gapp2026,
       author = {{Gapp}, Cyril and {Falco}, Aur{\'e}lien and {Evans-Soma}, Thomas M. and {Sing}, David K. and {Dholakia}, Shashank and {Parmentier}, Vivien and {Leconte}, J{\'e}r{\'e}my and {Ahrer}, Eva-Maria and {Fu}, Guangwei},
        title = "{Atmospheric asymmetries in WASP-121 b revealed by rotational transits detected with JWST}",
      journal = {Nature Astronomy},
         year = 2026,
        month = sep,
       volume = {10},
        pages = {1323-1333},
          doi = {10.1038/s41550-026-02887-6},
archivePrefix = {arXiv},
       eprint = {2606.19487},
 primaryClass = {astro-ph.EP},
       adsurl = {https://ui.adsabs.harvard.edu/abs/2026NatAs..10.1323G}
}

@ARTICLE{Wu2026,
       author = {{Wu}, Yunke and {Zhang}, Zixin and {Ma}, Xinyue and {Chen}, Zhangliang and {Wang}, Wenqin and {Liu}, Shangfei and {Yu}, Cong and {Chen}, Dichang and {Ma}, Bo},
        title = "{Evidence for a Nonzero Eccentricity Superpuff Exoplanet WASP-107 b Using JWST Occultation Observation}",
      journal = {\apjl},
         year = 2026,
        month = jan,
       volume = {996},
       number = {2},
          eid = {L28},
        pages = {L28},
          doi = {10.3847/2041-8213/ae2ac8},
archivePrefix = {arXiv},
       eprint = {2601.00640},
 primaryClass = {astro-ph.EP},
       adsurl = {https://ui.adsabs.harvard.edu/abs/2026ApJ...996L..28W}
}

@ARTICLE{Valizadegan2025,
       author = {{Valizadegan}, Hamed and {Martinho}, Miguel J.~S. and {Jenkins}, Jon M. and {Twicken}, Joseph D. and {Caldwell}, Douglas A. and {Maynard}, Patrick and {Wei}, Hongbo and {Zhong}, William and {Yates}, Charles and {Donald}, Sam and {Collins}, Karen A. and {Latham}, David and {Barkaoui}, Khalid and {Calkins}, Michael L. and {Carden}, Kylee and {Chazov}, Nikita and {Esquerdo}, Gilbert A. and {Guillot}, Tristan and {Krushinsky}, Vadim and {Nowak}, Grzegorz and {Rackham}, Benjamin V. and {Triaud}, Amaury and {Schwarz}, Richard P. and {Stephens}, Denise and {Stockdale}, Chris and {Watkins}, Cristilyn N. and {Wilkin}, Francis P.},
        title = "{ExoMiner++: Enhanced Transit Classification and a New Vetting Catalog for 2-minute TESS Data}",
      journal = {\aj},
         year = 2025,
        month = nov,
       volume = {170},
       number = {5},
          eid = {287},
        pages = {287},
          doi = {10.3847/1538-3881/ae03a4},
archivePrefix = {arXiv},
       eprint = {2502.09790},
 primaryClass = {astro-ph.EP},
       adsurl = {https://ui.adsabs.harvard.edu/abs/2025AJ....170..287V}
}

@ARTICLE{Dholakia2025,
       author = {{Dholakia}, Shashank and {Dholakia}, Shishir and {Pope}, Benjamin J.~S.},
        title = "{A General, Differentiable Transit Model for Ellipsoidal Occulters: Derivation, Application, and Forecast of Planetary Oblateness and Obliquity Constraints with JWST}",
      journal = {\apj},
         year = 2025,
        month = jul,
       volume = {987},
       number = {2},
          eid = {150},
        pages = {150},
          doi = {10.3847/1538-4357/addb4e},
archivePrefix = {arXiv},
       eprint = {2410.03449},
 primaryClass = {astro-ph.EP},
       adsurl = {https://ui.adsabs.harvard.edu/abs/2025ApJ...987..150D}
}

@ARTICLE{Howard2025,
       author = {{Howard}, Andrew W. and {Sinukoff}, Evan and {Blunt}, Sarah and {Petigura}, Erik A. and {Crossfield}, Ian J.~M. and {Isaacson}, Howard and {Kosiarek}, Molly and {Rubenzahl}, Ryan A. and {Brewer}, John M. and {Fulton}, Benjamin J. and {Dressing}, Courtney D. and {Hirsch}, Lea A. and {Knutson}, Heather and {Livingston}, John H. and {Mills}, Sean M. and {Roy}, Arpita and {Weiss}, Lauren M. and {Benneke}, Bjorn and {Ciardi}, David R. and {Christiansen}, Jessie L. and {Cochran}, William D. and {Crepp}, Justin R. and {Gonzales}, Erica and {Hansen}, Brad M.~S. and {Hardegree-Ullman}, Kevin and {Howell}, Steve B. and {L{\'e}pine}, S{\'e}bastien and {Martinez}, Arturo O. and {Rogers}, Leslie A. and {Schlieder}, Joshua E. and {Werner}, Michael and {Polanski}, Alex S. and {Angelo}, Isabel and {Beard}, Corey and {Behmard}, Aida and {Bouma}, Luke G. and {Brinkman}, Casey L. and {Chontos}, Ashley and {Dai}, Fei and {Dalba}, Paul A. and {Giacalone}, Steven and {Grunblatt}, Samuel K. and {Hill}, Michelle L. and {Kane}, Stephen R. and {Lubin}, Jack and {Mayo}, Andrew W. and {Mocnik}, Teo and {Murphy}, Joseph M. Akana and {Rice}, Malena and {Rosenthal}, Lee J. and {Tyler}, Dakotah and {Van Zandt}, Judah and {Yee}, Samuel W.},
        title = "{Planet Masses, Radii, and Orbits from NASA's K2 Mission}",
      journal = {\apjs},
         year = 2025,
        month = jun,
       volume = {278},
       number = {2},
          eid = {52},
        pages = {52},
          doi = {10.3847/1538-4365/adc5e4},
archivePrefix = {arXiv},
       eprint = {2502.04436},
 primaryClass = {astro-ph.EP},
       adsurl = {https://ui.adsabs.harvard.edu/abs/2025ApJS..278...52H}
}

@ARTICLE{Hon2025,
       author = {{Hon}, Marc and {Rappaport}, Saul and {Shporer}, Avi and {Vanderburg}, Andrew and {Collins}, Karen A. and {Watkins}, Cristilyn N. and {Schwarz}, Richard P. and {Barkaoui}, Khalid and {Yee}, Samuel W. and {Winn}, Joshua N. and {Polanski}, Alex S. and {Gilbert}, Emily A. and {Ciardi}, David R. and {Audenaert}, Jeroen and {Fong}, William and {Haviland}, Jack and {Hesse}, Katharine and {Muthukrishna}, Daniel and {Petitpas}, Glen and {Hadjiyska Schmelzer}, Ellie and {Narita}, Norio and {Fukui}, Akihiko and {Seager}, Sara and {Ricker}, George R.},
        title = "{A Disintegrating Rocky Planet with Prominent Comet-like Tails around a Bright Star}",
      journal = {\apjl},
         year = 2025,
        month = may,
       volume = {984},
       number = {1},
          eid = {L3},
        pages = {L3},
          doi = {10.3847/2041-8213/adbf21},
archivePrefix = {arXiv},
       eprint = {2501.05431},
 primaryClass = {astro-ph.EP},
       adsurl = {https://ui.adsabs.harvard.edu/abs/2025ApJ...984L...3H}
}

@ARTICLE{Gilbert2025,
       author = {{Gilbert}, Gregory J. and {Petigura}, Erik A. and {Entrican}, Paige M.},
        title = "{Planets larger than Neptune have elevated eccentricities}",
      journal = {Proceedings of the National Academy of Science},
         year = 2025,
        month = mar,
       volume = {122},
       number = {11},
          eid = {e2405295122},
        pages = {e2405295122},
          doi = {10.1073/pnas.2405295122},
archivePrefix = {arXiv},
       eprint = {2507.07840},
 primaryClass = {astro-ph.EP},
       adsurl = {https://ui.adsabs.harvard.edu/abs/2025PNAS..12205295G}
}

@ARTICLE{Liu2025,
       author = {{Liu}, Quanyi and {Zhu}, Wei and {Zhou}, Yifan and {Hu}, Zhecheng and {Lin}, Zitao and {Dai}, Fei and {Masuda}, Kento and {Wang}, Sharon X.},
        title = "{Detecting Planetary Oblateness in the Era of JWST: A Case Study of Kepler-167e}",
      journal = {\aj},
         year = 2025,
        month = feb,
       volume = {169},
       number = {2},
          eid = {79},
        pages = {79},
          doi = {10.3847/1538-3881/ad9b8c},
archivePrefix = {arXiv},
       eprint = {2406.11644},
 primaryClass = {astro-ph.EP},
       adsurl = {https://ui.adsabs.harvard.edu/abs/2025AJ....169...79L}
}

@ARTICLE{Murphy2024,
       author = {{Murphy}, Matthew M. and {Beatty}, Thomas G. and {Schlawin}, Everett and {Bell}, Taylor J. and {Line}, Michael R. and {Greene}, Thomas P. and {Parmentier}, Vivien and {Rauscher}, Emily and {Welbanks}, Luis and {Fortney}, Jonathan J. and {Rieke}, Marcia},
        title = "{Evidence for morning-to-evening limb asymmetry on the cool low-density exoplanet WASP-107 b}",
      journal = {Nature Astronomy},
         year = 2024,
        month = dec,
       volume = {8},
        pages = {1562-1574},
          doi = {10.1038/s41550-024-02367-9},
archivePrefix = {arXiv},
       eprint = {2406.09863},
 primaryClass = {astro-ph.EP},
       adsurl = {https://ui.adsabs.harvard.edu/abs/2024NatAs...8.1562M}
}

@software{Cassese2024software,
       author = {{Cassese}, Ben and {Vega}, Justin and {Lu}, Tiger and {Rice}, Malena and {Poddar}, Avishi and {Kipping}, Davida},
        title = "{squishyplanet: Non-spherical exoplanet transit modeling}",
 howpublished = {Astrophysics Source Code Library, record ascl:2412.025},
         year = 2024,
        month = dec,
          eid = {ascl:2412.025},
archivePrefix = {ascl},
       eprint = {2412.025},
       adsurl = {https://ui.adsabs.harvard.edu/abs/2024ascl.soft12025C}
}

@ARTICLE{Cassese2024,
       author = {{Cassese}, Ben and {Vega}, Justin and {Lu}, Tiger and {Rice}, Malena and {Poddar}, Avishi and {Kipping}, David},
        title = "{squishyplanet: modeling transits of non-spherical exoplanets in JAX}",
      journal = {The Journal of Open Source Software},
         year = 2024,
        month = aug,
       volume = {9},
       number = {100},
          eid = {6972},
        pages = {6972},
          doi = {10.21105/joss.06972},
archivePrefix = {arXiv},
       eprint = {2409.00167},
 primaryClass = {astro-ph.IM},
       adsurl = {https://ui.adsabs.harvard.edu/abs/2024JOSS....9.6972C}
}

@ARTICLE{Sing2024,
       author = {{Sing}, David K. and {Rustamkulov}, Zafar and {Thorngren}, Daniel P. and {Barstow}, Joanna K. and {Tremblin}, Pascal and {Alves de Oliveira}, Catarina and {Beck}, Tracy L. and {Birkmann}, Stephan M. and {Challener}, Ryan C. and {Crouzet}, Nicolas and {Espinoza}, N{\'e}stor and {Ferruit}, Pierre and {Giardino}, Giovanna and {Gressier}, Am{\'e}lie and {Lee}, Elspeth K.~H. and {Lewis}, Nikole K. and {Maiolino}, Roberto and {Manjavacas}, Elena and {Rauscher}, Bernard J. and {Sirianni}, Marco and {Valenti}, Jeff A.},
        title = "{A warm Neptune's methane reveals core mass and vigorous atmospheric mixing}",
      journal = {\nat},
         year = 2024,
        month = jun,
       volume = {630},
       number = {8018},
        pages = {831-835},
          doi = {10.1038/s41586-024-07395-z},
archivePrefix = {arXiv},
       eprint = {2405.11027},
 primaryClass = {astro-ph.EP},
       adsurl = {https://ui.adsabs.harvard.edu/abs/2024Natur.630..831S}
}

@ARTICLE{Leonardi2024,
       author = {{Leonardi}, P. and {Nascimbeni}, V. and {Granata}, V. and {Malavolta}, L. and {Borsato}, L. and {Biazzo}, K. and {Lanza}, A.~F. and {Desidera}, S. and {Piotto}, G. and {Nardiello}, D. and {Damasso}, M. and {Cunial}, A. and {Bedin}, L.~R.},
        title = "{TASTE. V. A new ground-based investigation of orbital decay in the ultra-hot Jupiter WASP-12b}",
      journal = {\aap},
         year = 2024,
        month = jun,
       volume = {686},
          eid = {A84},
        pages = {A84},
          doi = {10.1051/0004-6361/202348363},
archivePrefix = {arXiv},
       eprint = {2402.12120},
 primaryClass = {astro-ph.EP},
       adsurl = {https://ui.adsabs.harvard.edu/abs/2024A&A...686A..84L}
}

@ARTICLE{Akinsanmi2024,
       author = {{Akinsanmi}, B. and {Barros}, S.~C.~C. and {Lendl}, M. and {Carone}, L. and {Cubillos}, P.~E. and {Bekkelien}, A. and {Fortier}, A. and {Flor{\'e}n}, H.-G. and {Collier Cameron}, A. and {Bou{\'e}}, G. and {Bruno}, G. and {Demory}, B.-O. and {Brandeker}, A. and {Sousa}, S.~G. and {Wilson}, T.~G. and {Deline}, A. and {Bonfanti}, A. and {Scandariato}, G. and {Hooton}, M.~J. and {Correia}, A.~C.~M. and {Demangeon}, O.~D.~S. and {Smith}, A.~M.~S. and {Singh}, V. and {Alibert}, Y. and {Alonso}, R. and {Asquier}, J. and {B{\'a}rczy}, T. and {Barrado Navascues}, D. and {Baumjohann}, W. and {Beck}, M. and {Beck}, T. and {Benz}, W. and {Billot}, N. and {Bonfils}, X. and {Borsato}, L. and {Broeg}, C. and {Buder}, M. and {Charnoz}, S. and {Csizmadia}, Sz. and {Davies}, M.~B. and {Deleuil}, M. and {Delrez}, L. and {Ehrenreich}, D. and {Erikson}, A. and {Farinato}, J. and {Fossati}, L. and {Fridlund}, M. and {Gandolfi}, D. and {Gillon}, M. and {G{\"u}del}, M. and {G{\"u}nther}, M.~N. and {Heitzmann}, A. and {Helling}, Ch. and {Hoyer}, S. and {Isaak}, K.~G. and {Kiss}, L.~L. and {Lam}, K.~W.~F. and {Laskar}, J. and {Lecavelier des Etangs}, A. and {Magrin}, D. and {Maxted}, P.~F.~L. and {Mecina}, M. and {Mordasini}, C. and {Nascimbeni}, V. and {Olofsson}, G. and {Ottensamer}, R. and {Pagano}, I. and {Pall{\'e}}, E. and {Peter}, G. and {Piazza}, D. and {Piotto}, G. and {Pollacco}, D. and {Queloz}, D. and {Ragazzoni}, R. and {Rando}, N. and {Rauer}, H. and {Ribas}, I. and {Santos}, N.~C. and {S{\'e}gransan}, D. and {Simon}, A.~E. and {Stalport}, M. and {Szab{\'o}}, Gy. M. and {Thomas}, N. and {Udry}, S. and {Van Grootel}, V. and {Venturini}, J. and {Villaver}, E. and {Walton}, N.~A.},
        title = "{The tidal deformation and atmosphere of WASP-12 b from its phase curve★}",
      journal = {\aap},
         year = 2024,
        month = may,
       volume = {685},
          eid = {A63},
        pages = {A63},
          doi = {10.1051/0004-6361/202348502},
archivePrefix = {arXiv},
       eprint = {2402.10486},
 primaryClass = {astro-ph.EP},
       adsurl = {https://ui.adsabs.harvard.edu/abs/2024A&A...685A..63A}
}

@ARTICLE{Howard2023,
       author = {{Howard}, Ward S. and {Kowalski}, Adam F. and {Flagg}, Laura and {MacGregor}, Meredith A. and {Lim}, Olivia and {Radica}, Michael and {Piaulet}, Caroline and {Roy}, Pierre-Alexis and {Lafreni{\`e}re}, David and {Benneke}, Bj{\"o}rn and {Brown}, Alexander and {Espinoza}, N{\'e}stor and {Doyon}, Ren{\'e} and {Coulombe}, Louis-Philippe and {Johnstone}, Doug and {Cowan}, Nicolas B. and {Jayawardhana}, Ray and {Turner}, Jake D. and {Dang}, Lisa},
        title = "{Characterizing the Near-infrared Spectra of Flares from TRAPPIST-1 during JWST Transit Spectroscopy Observations}",
      journal = {\apj},
         year = 2023,
        month = dec,
       volume = {959},
       number = {1},
          eid = {64},
        pages = {64},
          doi = {10.3847/1538-4357/acfe75},
archivePrefix = {arXiv},
       eprint = {2310.03792},
 primaryClass = {astro-ph.EP},
       adsurl = {https://ui.adsabs.harvard.edu/abs/2023ApJ...959...64H}
}

@software{GrantWakeford2022,
       author = {{Grant}, David and {Wakeford}, Hannah R.},
        title = "{Exo-TiC/ExoTiC-LD: ExoTiC-LD v3.0.0}",
         year = 2022,
        month = dec,
          eid = {10.5281/zenodo.7437681},
          doi = {10.5281/zenodo.7437681},
      version = {v3.0.0},
    publisher = {Zenodo},
       adsurl = {https://ui.adsabs.harvard.edu/abs/2022zndo...7437681G}
}

@ARTICLE{Wong2022,
       author = {{Wong}, Ian and {Shporer}, Avi and {Vissapragada}, Shreyas and {Greklek-McKeon}, Michael and {Knutson}, Heather A. and {Winn}, Joshua N. and {Benneke}, Bj{\"o}rn},
        title = "{TESS Revisits WASP-12: Updated Orbital Decay Rate and Constraints on Atmospheric Variability}",
      journal = {\aj},
         year = 2022,
        month = apr,
       volume = {163},
       number = {4},
          eid = {175},
        pages = {175},
          doi = {10.3847/1538-3881/ac5680},
archivePrefix = {arXiv},
       eprint = {2201.08370},
 primaryClass = {astro-ph.EP},
       adsurl = {https://ui.adsabs.harvard.edu/abs/2022AJ....163..175W}
}

@ARTICLE{Barros2022,
       author = {{Barros}, S.~C.~C. and {Akinsanmi}, B. and {Bou{\'e}}, G. and {Smith}, A.~M.~S. and {Laskar}, J. and {Ulmer-Moll}, S. and {Lillo-Box}, J. and {Queloz}, D. and {Cameron}, A. Collier and {Sousa}, S.~G. and {Ehrenreich}, D. and {Hooton}, M.~J. and {Bruno}, G. and {Demory}, B.-O. and {Correia}, A.~C.~M. and {Demangeon}, O.~D.~S. and {Wilson}, T.~G. and {Bonfanti}, A. and {Hoyer}, S. and {Alibert}, Y. and {Alonso}, R. and {Escud{\'e}}, G. Anglada and {Barbato}, D. and {B{\'a}rczy}, T. and {Barrado}, D. and {Baumjohann}, W. and {Beck}, M. and {Beck}, T. and {Benz}, W. and {Bergomi}, M. and {Billot}, N. and {Bonfils}, X. and {Bouchy}, F. and {Brandeker}, A. and {Broeg}, C. and {Cabrera}, J. and {Cessa}, V. and {Charnoz}, S. and {Damme}, C.~C.~V. and {Davies}, M.~B. and {Deleuil}, M. and {Deline}, A. and {Delrez}, L. and {Erikson}, A. and {Fortier}, A. and {Fossati}, L. and {Fridlund}, M. and {Gandolfi}, D. and {Mu{\~n}oz}, A. Garc{\'\i}a and {Gillon}, M. and {G{\"u}del}, M. and {Isaak}, K.~G. and {Heng}, K. and {Kiss}, L. and {des Etangs}, A. Lecavelier and {Lendl}, M. and {Lovis}, C. and {Magrin}, D. and {Nascimbeni}, V. and {Maxted}, P.~F.~L. and {Olofsson}, G. and {Ottensamer}, R. and {Pagano}, I. and {Pall{\'e}}, E. and {Parviainen}, H. and {Peter}, G. and {Piotto}, G. and {Pollacco}, D. and {Ragazzoni}, R. and {Rando}, N. and {Rauer}, H. and {Ribas}, I. and {Santos}, N.~C. and {Scandariato}, G. and {S{\'e}gransan}, D. and {Simon}, A.~E. and {Steller}, M. and {Szab{\'o}}, Gy. M. and {Thomas}, N. and {Udry}, S. and {Ulmer}, B. and {Van Grootel}, V. and {Walton}, N.~A.},
        title = "{Detection of the tidal deformation of WASP-103b at 3 {\ensuremath{\sigma}} with CHEOPS}",
      journal = {\aap},
         year = 2022,
        month = jan,
       volume = {657},
          eid = {A52},
        pages = {A52},
          doi = {10.1051/0004-6361/202142196},
archivePrefix = {arXiv},
       eprint = {2201.03328},
 primaryClass = {astro-ph.EP},
       adsurl = {https://ui.adsabs.harvard.edu/abs/2022A&A...657A..52B}
}

@ARTICLE{Wahl2021,
       author = {{Wahl}, Sean M. and {Thorngren}, Daniel and {Lu}, Tiger and {Militzer}, Burkhard},
        title = "{Tidal Response and Shape of Hot Jupiters}",
      journal = {\apj},
         year = 2021,
        month = nov,
       volume = {921},
       number = {2},
          eid = {105},
        pages = {105},
          doi = {10.3847/1538-4357/ac1a72},
archivePrefix = {arXiv},
       eprint = {2308.04966},
 primaryClass = {astro-ph.EP},
       adsurl = {https://ui.adsabs.harvard.edu/abs/2021ApJ...921..105W}
}

@ARTICLE{Piaulet2021,
       author = {{Piaulet}, Caroline and {Benneke}, Bj{\"o}rn and {Rubenzahl}, Ryan A. and {Howard}, Andrew W. and {Lee}, Eve J. and {Thorngren}, Daniel and {Angus}, Ruth and {Peterson}, Merrin and {Schlieder}, Joshua E. and {Werner}, Michael and {Kreidberg}, Laura and {Jaouni}, Tareq and {Crossfield}, Ian J.~M. and {Ciardi}, David R. and {Petigura}, Erik A. and {Livingston}, John and {Dressing}, Courtney D. and {Fulton}, Benjamin J. and {Beichman}, Charles and {Christiansen}, Jessie L. and {Gorjian}, Varoujan and {Hardegree-Ullman}, Kevin K. and {Krick}, Jessica and {Sinukoff}, Evan},
        title = "{WASP-107b's Density Is Even Lower: A Case Study for the Physics of Planetary Gas Envelope Accretion and Orbital Migration}",
      journal = {\aj},
         year = 2021,
        month = feb,
       volume = {161},
       number = {2},
          eid = {70},
        pages = {70},
          doi = {10.3847/1538-3881/abcd3c},
archivePrefix = {arXiv},
       eprint = {2011.13444},
 primaryClass = {astro-ph.EP},
       adsurl = {https://ui.adsabs.harvard.edu/abs/2021AJ....161...70P}
}

@ARTICLE{Benz2021,
       author = {{Benz}, W. and {Broeg}, C. and {Fortier}, A. and {Rando}, N. and {Beck}, T. and {Beck}, M. and {Queloz}, D. and {Ehrenreich}, D. and {Maxted}, P.~F.~L. and {Isaak}, K.~G. and {Billot}, N. and {Alibert}, Y. and {Alonso}, R. and {Ant{\'o}nio}, C. and {Asquier}, J. and {Bandy}, T. and {B{\'a}rczy}, T. and {Barrado}, D. and {Barros}, S.~C.~C. and {Baumjohann}, W. and {Bekkelien}, A. and {Bergomi}, M. and {Biondi}, F. and {Bonfils}, X. and {Borsato}, L. and {Brandeker}, A. and {Busch}, M.-D. and {Cabrera}, J. and {Cessa}, V. and {Charnoz}, S. and {Chazelas}, B. and {Collier Cameron}, A. and {Corral Van Damme}, C. and {Cortes}, D. and {Davies}, M.~B. and {Deleuil}, M. and {Deline}, A. and {Delrez}, L. and {Demangeon}, O. and {Demory}, B.~O. and {Erikson}, A. and {Farinato}, J. and {Fossati}, L. and {Fridlund}, M. and {Futyan}, D. and {Gandolfi}, D. and {Garcia Munoz}, A. and {Gillon}, M. and {Guterman}, P. and {Gutierrez}, A. and {Hasiba}, J. and {Heng}, K. and {Hernandez}, E. and {Hoyer}, S. and {Kiss}, L.~L. and {Kovacs}, Z. and {Kuntzer}, T. and {Laskar}, J. and {Lecavelier des Etangs}, A. and {Lendl}, M. and {L{\'o}pez}, A. and {Lora}, I. and {Lovis}, C. and {L{\"u}ftinger}, T. and {Magrin}, D. and {Malvasio}, L. and {Marafatto}, L. and {Michaelis}, H. and {de Miguel}, D. and {Modrego}, D. and {Munari}, M. and {Nascimbeni}, V. and {Olofsson}, G. and {Ottacher}, H. and {Ottensamer}, R. and {Pagano}, I. and {Palacios}, R. and {Pall{\'e}}, E. and {Peter}, G. and {Piazza}, D. and {Piotto}, G. and {Pizarro}, A. and {Pollaco}, D. and {Ragazzoni}, R. and {Ratti}, F. and {Rauer}, H. and {Ribas}, I. and {Rieder}, M. and {Rohlfs}, R. and {Safa}, F. and {Salatti}, M. and {Santos}, N.~C. and {Scandariato}, G. and {S{\'e}gransan}, D. and {Simon}, A.~E. and {Smith}, A.~M.~S. and {Sordet}, M. and {Sousa}, S.~G. and {Steller}, M. and {Szab{\'o}}, G.~M. and {Szoke}, J. and {Thomas}, N. and {Tschentscher}, M. and {Udry}, S. and {Van Grootel}, V. and {Viotto}, V. and {Walter}, I. and {Walton}, N.~A. and {Wildi}, F. and {Wolter}, D.},
        title = "{The CHEOPS mission}",
      journal = {Experimental Astronomy},
         year = 2021,
        month = feb,
       volume = {51},
       number = {1},
        pages = {109-151},
          doi = {10.1007/s10686-020-09679-4},
archivePrefix = {arXiv},
       eprint = {2009.11633},
 primaryClass = {astro-ph.IM},
       adsurl = {https://ui.adsabs.harvard.edu/abs/2021ExA....51..109B}
}

@ARTICLE{Lendl2020,
       author = {{Lendl}, M. and {Csizmadia}, Sz. and {Deline}, A. and {Fossati}, L. and {Kitzmann}, D. and {Heng}, K. and {Hoyer}, S. and {Salmon}, S. and {Benz}, W. and {Broeg}, C. and {Ehrenreich}, D. and {Fortier}, A. and {Queloz}, D. and {Bonfanti}, A. and {Brandeker}, A. and {Collier Cameron}, A. and {Delrez}, L. and {Garcia Mu{\~n}oz}, A. and {Hooton}, M.~J. and {Maxted}, P.~F.~L. and {Morris}, B.~M. and {Van Grootel}, V. and {Wilson}, T.~G. and {Alibert}, Y. and {Alonso}, R. and {Asquier}, J. and {Bandy}, T. and {B{\'a}rczy}, T. and {Barrado}, D. and {Barros}, S.~C.~C. and {Baumjohann}, W. and {Beck}, M. and {Beck}, T. and {Bekkelien}, A. and {Bergomi}, M. and {Billot}, N. and {Biondi}, F. and {Bonfils}, X. and {Bourrier}, V. and {Busch}, M.-D. and {Cabrera}, J. and {Cessa}, V. and {Charnoz}, S. and {Chazelas}, B. and {Corral Van Damme}, C. and {Davies}, M.~B. and {Deleuil}, M. and {Demangeon}, O.~D.~S. and {Demory}, B.-O. and {Erikson}, A. and {Farinato}, J. and {Fridlund}, M. and {Futyan}, D. and {Gandolfi}, D. and {Gillon}, M. and {Guterman}, P. and {Hasiba}, J. and {Hernandez}, E. and {Isaak}, K.~G. and {Kiss}, L. and {Kuntzer}, T. and {Lecavelier des Etangs}, A. and {L{\"u}ftinger}, T. and {Laskar}, J. and {Lovis}, C. and {Magrin}, D. and {Malvasio}, L. and {Marafatto}, L. and {Michaelis}, H. and {Munari}, M. and {Nascimbeni}, V. and {Olofsson}, G. and {Ottacher}, H. and {Ottensamer}, R. and {Pagano}, I. and {Pall{\'e}}, E. and {Peter}, G. and {Piazza}, D. and {Piotto}, G. and {Pollacco}, D. and {Ratti}, F. and {Rauer}, H. and {Ragazzoni}, R. and {Rando}, N. and {Ribas}, I. and {Rieder}, M. and {Rohlfs}, R. and {Safa}, F. and {Santos}, N.~C. and {Scandariato}, G. and {S{\'e}gransan}, D. and {Simon}, A.~E. and {Singh}, V. and {Smith}, A.~M.~S. and {Sordet}, M. and {Sousa}, S.~G. and {Steller}, M. and {Szab{\'o}}, Gy. M. and {Thomas}, N. and {Tschentscher}, M. and {Udry}, S. and {Viotto}, V. and {Walter}, I. and {Walton}, N.~A. and {Wildi}, F. and {Wolter}, D.},
        title = "{The hot dayside and asymmetric transit of WASP-189 b seen by CHEOPS}",
      journal = {\aap},
         year = 2020,
        month = nov,
       volume = {643},
          eid = {A94},
        pages = {A94},
          doi = {10.1051/0004-6361/202038677},
archivePrefix = {arXiv},
       eprint = {2009.13403},
 primaryClass = {astro-ph.EP},
       adsurl = {https://ui.adsabs.harvard.edu/abs/2020A&A...643A..94L}
}

@ARTICLE{Caldwell2020,
       author = {{Caldwell}, Douglas A. and {Tenenbaum}, Peter and {Twicken}, Joseph D. and {Jenkins}, Jon M. and {Ting}, Eric and {Smith}, Jeffrey C. and {Hedges}, Christina and {Fausnaugh}, Michael M. and {Rose}, Mark and {Burke}, Christopher},
        title = "{TESS Science Processing Operations Center FFI Target List Products}",
      journal = {Research Notes of the American Astronomical Society},
         year = 2020,
        month = nov,
       volume = {4},
       number = {11},
          eid = {201},
        pages = {201},
          doi = {10.3847/2515-5172/abc9b3},
archivePrefix = {arXiv},
       eprint = {2011.05495},
 primaryClass = {astro-ph.EP},
       adsurl = {https://ui.adsabs.harvard.edu/abs/2020RNAAS...4..201C}
}

@ARTICLE{Hoyer2020,
       author = {{Hoyer}, S. and {Guterman}, P. and {Demangeon}, O. and {Sousa}, S.~G. and {Deleuil}, M. and {Meunier}, J.~C. and {Benz}, W.},
        title = "{Expected performances of the Characterising Exoplanet Satellite (CHEOPS). III. Data reduction pipeline: architecture and simulated performances}",
      journal = {\aap},
         year = 2020,
        month = mar,
       volume = {635},
          eid = {A24},
        pages = {A24},
          doi = {10.1051/0004-6361/201936325},
archivePrefix = {arXiv},
       eprint = {1909.08363},
 primaryClass = {astro-ph.IM},
       adsurl = {https://ui.adsabs.harvard.edu/abs/2020A&A...635A..24H}
}

@ARTICLE{Yee2020,
       author = {{Yee}, Samuel W. and {Winn}, Joshua N. and {Knutson}, Heather A. and {Patra}, Kishore C. and {Vissapragada}, Shreyas and {Zhang}, Michael M. and {Holman}, Matthew J. and {Shporer}, Avi and {Wright}, Jason T.},
        title = "{The Orbit of WASP-12b Is Decaying}",
      journal = {\apjl},
         year = 2020,
        month = jan,
       volume = {888},
       number = {1},
          eid = {L5},
        pages = {L5},
          doi = {10.3847/2041-8213/ab5c16},
archivePrefix = {arXiv},
       eprint = {1911.09131},
 primaryClass = {astro-ph.EP},
       adsurl = {https://ui.adsabs.harvard.edu/abs/2020ApJ...888L...5Y}
}

@ARTICLE{Stassun2019,
       author = {{Stassun}, Keivan G. and {Oelkers}, Ryan J. and {Paegert}, Martin and {Torres}, Guillermo and {Pepper}, Joshua and {De Lee}, Nathan and {Collins}, Kevin and {Latham}, David W. and {Muirhead}, Philip S. and {Chittidi}, Jay and {Rojas-Ayala}, B{\'a}rbara and {Fleming}, Scott W. and {Rose}, Mark E. and {Tenenbaum}, Peter and {Ting}, Eric B. and {Kane}, Stephen R. and {Barclay}, Thomas and {Bean}, Jacob L. and {Brassuer}, C.~E. and {Charbonneau}, David and {Ge}, Jian and {Lissauer}, Jack J. and {Mann}, Andrew W. and {McLean}, Brian and {Mullally}, Susan and {Narita}, Norio and {Plavchan}, Peter and {Ricker}, George R. and {Sasselov}, Dimitar and {Seager}, S. and {Sharma}, Sanjib and {Shiao}, Bernie and {Sozzetti}, Alessandro and {Stello}, Dennis and {Vanderspek}, Roland and {Wallace}, Geoff and {Winn}, Joshua N.},
        title = "{The Revised TESS Input Catalog and Candidate Target List}",
      journal = {\aj},
         year = 2019,
        month = oct,
       volume = {158},
       number = {4},
          eid = {138},
        pages = {138},
          doi = {10.3847/1538-3881/ab3467},
archivePrefix = {arXiv},
       eprint = {1905.10694},
 primaryClass = {astro-ph.SR},
       adsurl = {https://ui.adsabs.harvard.edu/abs/2019AJ....158..138S}
}

@ARTICLE{Zieba2019,
       author = {{Zieba}, S. and {Zwintz}, K. and {Kenworthy}, M.~A. and {Kennedy}, G.~M.},
        title = "{Transiting exocomets detected in broadband light by TESS in the {\ensuremath{\beta}} Pictoris system}",
      journal = {\aap},
         year = 2019,
        month = may,
       volume = {625},
          eid = {L13},
        pages = {L13},
          doi = {10.1051/0004-6361/201935552},
archivePrefix = {arXiv},
       eprint = {1903.11071},
 primaryClass = {astro-ph.SR},
       adsurl = {https://ui.adsabs.harvard.edu/abs/2019A&A...625L..13Z}
}

@ARTICLE{SandfordKipping2019,
       author = {{Sandford}, Emily and {Kipping}, David},
        title = "{Shadow Imaging of Transiting Objects}",
      journal = {\aj},
         year = 2019,
        month = feb,
       volume = {157},
       number = {2},
          eid = {42},
        pages = {42},
          doi = {10.3847/1538-3881/aaf565},
archivePrefix = {arXiv},
       eprint = {1812.01618},
 primaryClass = {astro-ph.EP},
       adsurl = {https://ui.adsabs.harvard.edu/abs/2019AJ....157...42S}
}

@ARTICLE{Akinsanmi2019,
       author = {{Akinsanmi}, B. and {Barros}, S.~C.~C. and {Santos}, N.~C. and {Correia}, A.~C.~M. and {Maxted}, P.~F.~L. and {Bou{\'e}}, G. and {Laskar}, J.},
        title = "{Detectability of shape deformation in short-period exoplanets}",
      journal = {\aap},
         year = 2019,
        month = jan,
       volume = {621},
          eid = {A117},
        pages = {A117},
          doi = {10.1051/0004-6361/201834215},
archivePrefix = {arXiv},
       eprint = {1812.04538},
 primaryClass = {astro-ph.EP},
       adsurl = {https://ui.adsabs.harvard.edu/abs/2019A&A...621A.117A}
}

@software{LightkurveCollaboration2018,
       author = {{Lightkurve Collaboration} and {Cardoso}, Jos{\'e} Vin{\'\i}cius de Miranda and {Hedges}, Christina and {Gully-Santiago}, Michael and {Saunders}, Nicholas and {Cody}, Ann Marie and {Barclay}, Thomas and {Hall}, Oliver and {Sagear}, Sheila and {Turtelboom}, Emma and {Zhang}, Johnny and {Tzanidakis}, Andy and {Mighell}, Ken and {Coughlin}, Jeff and {Bell}, Keaton and {Berta-Thompson}, Zach and {Williams}, Peter and {Dotson}, Jessie and {Barentsen}, Geert},
        title = "{Lightkurve: Kepler and TESS time series analysis in Python}",
 howpublished = {Astrophysics Source Code Library, record ascl:1812.013},
         year = 2018,
        month = dec,
          eid = {ascl:1812.013},
archivePrefix = {ascl},
       eprint = {1812.013},
       adsurl = {https://ui.adsabs.harvard.edu/abs/2018ascl.soft12013L}
}

@ARTICLE{Boyajian2018,
       author = {{Boyajian}, Tabetha. S. and {Alonso}, Roi and {Ammerman}, Alex and {Armstrong}, David and {Asensio Ramos}, A. and {Barkaoui}, K. and {Beatty}, Thomas G. and {Benkhaldoun}, Z. and {Benni}, Paul and {Bentley}, Rory O. and {Berdyugin}, Andrei and {Berdyugina}, Svetlana and {Bergeron}, Serge and {Bieryla}, Allyson and {Blain}, Michaela G. and {Capetillo Blanco}, Alicia and {Bodman}, Eva H.~L. and {Boucher}, Anne and {Bradley}, Mark and {Brincat}, Stephen M. and {Brink}, Thomas G. and {Briol}, John and {Brown}, David J.~A. and {Budaj}, J. and {Burdanov}, A. and {Cale}, B. and {Aznar Carbo}, Miguel and {Castillo Garc{\'\i}a}, R. and {Clark}, Wendy J. and {Clayton}, Geoffrey C. and {Clem}, James L. and {Coker}, Phillip H. and {Cook}, Evan M. and {Copperwheat}, Chris M. and {Curtis}, J.~L. and {Cutri}, R.~M. and {Cseh}, B. and {Cynamon}, C.~H. and {Daniels}, Alex J. and {Davenport}, James R.~A. and {Deeg}, Hans J. and {De Lorenzo}, Roberto and {de Jaeger}, Thomas and {Desrosiers}, Jean-Bruno and {Dolan}, John and {Dowhos}, D.~J. and {Dubois}, Franky and {Durkee}, R. and {Dvorak}, Shawn and {Easley}, Lynn and {Edwards}, N. and {Ellis}, Tyler G. and {Erdelyi}, Emery and {Ertel}, Steve and {Farf{\'a}n}, Rafael. G. and {Farihi}, J. and {Filippenko}, Alexei V. and {Foxell}, Emma and {Gandolfi}, Davide and {Garcia}, Faustino and {Giddens}, F. and {Gillon}, M. and {Gonz{\'a}lez-Carballo}, Juan-Luis and {Gonz{\'a}lez-Fern{\'a}ndez}, C. and {Gonz{\'a}lez Hern{\'a}ndez}, J.~I. and {Graham}, Keith A. and {Greene}, Kenton A. and {Gregorio}, J. and {Hallakoun}, Na'ama and {Hanyecz}, Ott{\'o} and {Harp}, G.~R. and {Henry}, Gregory W. and {Herrero}, E. and {Hildbold}, Caleb F. and {Hinzel}, D. and {Holgado}, G. and {Ign{\'a}cz}, Bernadett and {Ilyin}, Ilya and {Ivanov}, Valentin D. and {Jehin}, E. and {Jermak}, Helen E. and {Johnston}, Steve and {Kafka}, S. and {Kalup}, Csilla and {Kardasis}, Emmanuel and {Kaspi}, Shai and {Kennedy}, Grant M. and {Kiefer}, F. and {Kielty}, C.~L. and {Kessler}, Dennis and {Kiiskinen}, H. and {Killestein}, T.~L. and {King}, Ronald A. and {Kollar}, V. and {Korhonen}, H. and {Kotnik}, C. and {K{\"o}nyves-T{\'o}th}, R{\'e}ka and {Kriskovics}, Levente and {Krumm}, Nathan and {Krushinsky}, Vadim and {Kundra}, E. and {Lachapelle}, Francois-Rene and {LaCourse}, D. and {Lake}, P. and {Lam}, Kristine and {Lamb}, Gavin P. and {Lane}, Dave and {Lau}, Marie Wingyee and {Lewin}, Pablo and {Lintott}, Chris and {Lisse}, Carey and {Logie}, Ludwig and {Longeard}, Nicolas and {Lopez Villanueva}, M. and {Whit Ludington}, E. and {Mainzer}, A. and {Malo}, Lison and {Maloney}, Chris and {Mann}, A. and {Mantero}, A. and {Marengo}, Massimo and {Marchant}, Jon and {Mart{\'\i}nez Gonz{\'a}lez}, M.~J. and {Masiero}, Joseph R. and {Mauerhan}, Jon C. and {McCormac}, James and {McNeely}, Aaron and {Meng}, Huan Y.~A. and {Miller}, Mike and {Molnar}, Lawrence A. and {Morales}, J.~C. and {Morris}, Brett M. and {Muterspaugh}, Matthew W. and {Nespral}, David and {Nugent}, C.~R. and {Nugent}, Katherine M. and {Odasso}, A. and {O'Keeffe}, Derek and {Oksanen}, A. and {O'Meara}, John M. and {Ordasi}, Andr{\'a}s and {Osborn}, Hugh and {Ott}, John J. and {Parks}, J.~R. and {Rodriguez Perez}, Diego and {Petriew}, Vance and {Pickard}, R. and {P{\'a}l}, Andr{\'a}s and {Plavchan}, P. and {Pollacco}, Don and {Pozo Nu{\~n}ez}, F. and {Pozuelos}, F.~J. and {Rau}, Steve and {Redfield}, Seth and {Relles}, Howard and {Ribas}, Ignasi and {Richards}, Jon and {Saario}, Joonas L.~O. and {Safron}, Emily J. and {Sallai}, J. Martin and {S{\'a}rneczky}, Kriszti{\'a}n and {Schaefer}, Bradley E. and {Schumer}, Clea F. and {Schwartzendruber}, Madison and {Siegel}, Michael H. and {Siemion}, Andrew P.~V. and {Simmons}, Brooke D. and {Simon}, Joshua D. and {Sim{\'o}n-D{\'\i}az}, S. and {Sitko}, Michael L. and {Socas-Navarro}, Hector and {S{\'o}dor}, {\'A}. and {Starkey}, Donn and {Steele}, Iain A. and {Stone}, Geoff and {Strassmeier}, Klaus G. and {Street}, R.~A. and {Sullivan}, Tricia and {Suomela}, J. and {Swift}, J.~J. and {Szab{\'o}}, Gyula M. and {Szab{\'o}}, R{\'o}bert and {Szak{\'a}ts}, R{\'o}bert and {Szalai}, Tam{\'a}s and {Tanner}, Angelle M. and {Toledo-Padr{\'o}n}, B. and {Tordai}, Tam{\'a}s and {Triaud}, Amaury H.~M.~J. and {Turner}, Jake D. and {Ulowetz}, Joseph H. and {Urbanik}, Marian and {Vanaverbeke}, Siegfried and {Vanderburg}, Andrew and {Vida}, Kriszti{\'a}n and {Vietje}, Brad P. and {Vink{\'o}}, J{\'o}zsef and {von Braun}, K. and {Waagen}, Elizabeth O. and {Walsh}, Dan and {Watson}, Christopher A.},
        title = "{The First Post-Kepler Brightness Dips of KIC 8462852}",
      journal = {\apjl},
         year = 2018,
        month = jan,
       volume = {853},
       number = {1},
          eid = {L8},
        pages = {L8},
          doi = {10.3847/2041-8213/aaa405},
archivePrefix = {arXiv},
       eprint = {1801.00732},
 primaryClass = {astro-ph.SR},
       adsurl = {https://ui.adsabs.harvard.edu/abs/2018ApJ...853L...8B}
}

@ARTICLE{Katz2017,
       author = {{Katz}, J.~I.},
        title = "{Can dips of Boyajian's star be explained by circumsolar rings?}",
      journal = {\mnras},
         year = 2017,
        month = nov,
       volume = {471},
       number = {3},
        pages = {3680-3685},
          doi = {10.1093/mnras/stx1876},
archivePrefix = {arXiv},
       eprint = {1705.08377},
 primaryClass = {astro-ph.EP},
       adsurl = {https://ui.adsabs.harvard.edu/abs/2017MNRAS.471.3680K}
}

@ARTICLE{Bonomo2017,
       author = {{Bonomo}, A.~S. and {Desidera}, S. and {Benatti}, S. and {Borsa}, F. and {Crespi}, S. and {Damasso}, M. and {Lanza}, A.~F. and {Sozzetti}, A. and {Lodato}, G. and {Marzari}, F. and {Boccato}, C. and {Claudi}, R.~U. and {Cosentino}, R. and {Covino}, E. and {Gratton}, R. and {Maggio}, A. and {Micela}, G. and {Molinari}, E. and {Pagano}, I. and {Piotto}, G. and {Poretti}, E. and {Smareglia}, R. and {Affer}, L. and {Biazzo}, K. and {Bignamini}, A. and {Esposito}, M. and {Giacobbe}, P. and {H{\'e}brard}, G. and {Malavolta}, L. and {Maldonado}, J. and {Mancini}, L. and {Martinez Fiorenzano}, A. and {Masiero}, S. and {Nascimbeni}, V. and {Pedani}, M. and {Rainer}, M. and {Scandariato}, G.},
        title = "{The GAPS Programme with HARPS-N at TNG . XIV. Investigating giant planet migration history via improved eccentricity and mass determination for 231 transiting planets}",
      journal = {\aap},
         year = 2017,
        month = jun,
       volume = {602},
          eid = {A107},
        pages = {A107},
          doi = {10.1051/0004-6361/201629882},
archivePrefix = {arXiv},
       eprint = {1704.00373},
 primaryClass = {astro-ph.EP},
       adsurl = {https://ui.adsabs.harvard.edu/abs/2017A&A...602A.107B}
}

@ARTICLE{Wright2016,
       author = {{Wright}, Jason T. and {Sigurdsson}, Steinn},
        title = "{Families of Plausible Solutions to the Puzzle of Boyajian{\textquoteright}s Star}",
      journal = {\apjl},
         year = 2016,
        month = sep,
       volume = {829},
       number = {1},
          eid = {L3},
        pages = {L3},
          doi = {10.3847/2041-8205/829/1/L3},
archivePrefix = {arXiv},
       eprint = {1609.03505},
 primaryClass = {astro-ph.GA},
       adsurl = {https://ui.adsabs.harvard.edu/abs/2016ApJ...829L...3W}
}

@ARTICLE{Davenport2016,
       author = {{Davenport}, James R.~A.},
        title = "{The Kepler Catalog of Stellar Flares}",
      journal = {\apj},
         year = 2016,
        month = sep,
       volume = {829},
       number = {1},
          eid = {23},
        pages = {23},
          doi = {10.3847/0004-637X/829/1/23},
archivePrefix = {arXiv},
       eprint = {1607.03494},
 primaryClass = {astro-ph.SR},
       adsurl = {https://ui.adsabs.harvard.edu/abs/2016ApJ...829...23D}
}

@ARTICLE{Bodman2016,
       author = {{Bodman}, Eva H.~L. and {Quillen}, Alice},
        title = "{KIC 8462852: Transit of a Large Comet Family}",
      journal = {\apjl},
         year = 2016,
        month = mar,
       volume = {819},
       number = {2},
          eid = {L34},
        pages = {L34},
          doi = {10.3847/2041-8205/819/2/L34},
archivePrefix = {arXiv},
       eprint = {1511.08821},
 primaryClass = {astro-ph.EP},
       adsurl = {https://ui.adsabs.harvard.edu/abs/2016ApJ...819L..34B}
}

@ARTICLE{YeeVissapragada2026,
       author = {{Yee}, Samuel W. and {Vissapragada}, Shreyas},
        title = "{``Popcorn Planets'' Are Not Actively Inflated by Eccentricity Tides}",
      journal = {\apjl},
         year = 2026,
        month = apr,
       volume = {1000},
       number = {2},
          eid = {L54},
        pages = {L54},
          doi = {10.3847/2041-8213/ae517e},
archivePrefix = {arXiv},
       eprint = {2511.07746},
 primaryClass = {astro-ph.EP},
       adsurl = {https://scixplorer.org/abs/2026ApJ..1000L..54Y}
}

@ARTICLE{Kreidberg2015,
       author = {{Kreidberg}, Laura},
        title = "{batman: BAsic Transit Model cAlculatioN in Python}",
      journal = {\pasp},
         year = 2015,
        month = nov,
       volume = {127},
       number = {957},
        pages = {1161},
          doi = {10.1086/683602},
archivePrefix = {arXiv},
       eprint = {1507.08285},
 primaryClass = {astro-ph.EP},
       adsurl = {https://ui.adsabs.harvard.edu/abs/2015PASP..127.1161K}
}

@ARTICLE{VanEylen2015,
       author = {{Van Eylen}, Vincent and {Albrecht}, Simon},
        title = "{Eccentricity from Transit Photometry: Small Planets in Kepler Multi-planet Systems Have Low Eccentricities}",
      journal = {\apj},
         year = 2015,
        month = aug,
       volume = {808},
       number = {2},
          eid = {126},
        pages = {126},
          doi = {10.1088/0004-637X/808/2/126},
archivePrefix = {arXiv},
       eprint = {1505.02814},
 primaryClass = {astro-ph.EP},
       adsurl = {https://ui.adsabs.harvard.edu/abs/2015ApJ...808..126V}
}

@ARTICLE{Korpela2015,
       author = {{Korpela}, Eric J. and {Sallmen}, Shauna M. and {Leystra Greene}, Diana},
        title = "{Modeling Indications of Technology in Planetary Transit Light Curves-Dark-side Illumination}",
      journal = {\apj},
         year = 2015,
        month = aug,
       volume = {809},
       number = {2},
          eid = {139},
        pages = {139},
          doi = {10.1088/0004-637X/809/2/139},
archivePrefix = {arXiv},
       eprint = {1505.07399},
 primaryClass = {astro-ph.EP},
       adsurl = {https://ui.adsabs.harvard.edu/abs/2015ApJ...809..139K}
}

@ARTICLE{Southworth2015,
       author = {{Southworth}, John and {Mancini}, L. and {Ciceri}, S. and {Budaj}, J. and {Dominik}, M. and {Figuera Jaimes}, R. and {Haugb{\o}lle}, T. and {J{\o}rgensen}, U.~G. and {Popovas}, A. and {Rabus}, M. and {Rahvar}, S. and {von Essen}, C. and {Schmidt}, R.~W. and {Wertz}, O. and {Alsubai}, K.~A. and {Bozza}, V. and {Bramich}, D.~M. and {Calchi Novati}, S. and {D'Ago}, G. and {Hinse}, T.~C. and {Henning}, Th. and {Hundertmark}, M. and {Juncher}, D. and {Korhonen}, H. and {Skottfelt}, J. and {Snodgrass}, C. and {Starkey}, D. and {Surdej}, J.},
        title = "{High-precision photometry by telescope defocusing - VII. The ultrashort period planet WASP-103}",
      journal = {\mnras},
         year = 2015,
        month = feb,
       volume = {447},
       number = {1},
        pages = {711-721},
          doi = {10.1093/mnras/stu2394},
archivePrefix = {arXiv},
       eprint = {1411.2767},
 primaryClass = {astro-ph.EP},
       adsurl = {https://ui.adsabs.harvard.edu/abs/2015MNRAS.447..711S}
}

@ARTICLE{Correia2014,
       author = {{Correia}, Alexandre C.~M.},
        title = "{Transit light curve and inner structure of close-in planets}",
      journal = {\aap},
         year = 2014,
        month = oct,
       volume = {570},
          eid = {L5},
        pages = {L5},
          doi = {10.1051/0004-6361/201424733},
archivePrefix = {arXiv},
       eprint = {1410.5495},
 primaryClass = {astro-ph.EP},
       adsurl = {https://ui.adsabs.harvard.edu/abs/2014A&A...570L...5C}
}

@ARTICLE{Kipping2014,
       author = {{Kipping}, David M.},
        title = "{Characterizing distant worlds with asterodensity profiling}",
      journal = {\mnras},
         year = 2014,
        month = may,
       volume = {440},
       number = {3},
        pages = {2164-2184},
          doi = {10.1093/mnras/stu318},
archivePrefix = {arXiv},
       eprint = {1311.1170},
 primaryClass = {astro-ph.EP},
       adsurl = {https://ui.adsabs.harvard.edu/abs/2014MNRAS.440.2164K}
}

@ARTICLE{Rappaport2012,
       author = {{Rappaport}, S. and {Levine}, A. and {Chiang}, E. and {El Mellah}, I. and {Jenkins}, J. and {Kalomeni}, B. and {Kite}, E.~S. and {Kotson}, M. and {Nelson}, L. and {Rousseau-Nepton}, L. and {Tran}, K.},
        title = "{Possible Disintegrating Short-period Super-Mercury Orbiting KIC 12557548}",
      journal = {\apj},
         year = 2012,
        month = jun,
       volume = {752},
       number = {1},
          eid = {1},
        pages = {1},
          doi = {10.1088/0004-637X/752/1/1},
archivePrefix = {arXiv},
       eprint = {1201.2662},
 primaryClass = {astro-ph.EP},
       adsurl = {https://ui.adsabs.harvard.edu/abs/2012ApJ...752....1R}
}

@ARTICLE{Kipping2011,
       author = {{Kipping}, David M.},
        title = "{LUNA: an algorithm for generating dynamic planet-moon transits}",
      journal = {\mnras},
         year = 2011,
        month = sep,
       volume = {416},
       number = {1},
        pages = {689-709},
          doi = {10.1111/j.1365-2966.2011.19086.x},
archivePrefix = {arXiv},
       eprint = {1105.3499},
 primaryClass = {astro-ph.EP},
       adsurl = {https://ui.adsabs.harvard.edu/abs/2011MNRAS.416..689K}
}

@ARTICLE{Kipping2010,
       author = {{Kipping}, David M.},
        title = "{Binning is sinning: morphological light-curve distortions due to finite integration time}",
      journal = {\mnras},
         year = 2010,
        month = nov,
       volume = {408},
       number = {3},
        pages = {1758-1769},
          doi = {10.1111/j.1365-2966.2010.17242.x},
archivePrefix = {arXiv},
       eprint = {1004.3741},
 primaryClass = {astro-ph.EP},
       adsurl = {https://ui.adsabs.harvard.edu/abs/2010MNRAS.408.1758K}
}

@ARTICLE{Teachey2018,
       author = {{Teachey}, Alex and {Kipping}, David M.},
        title = "{Evidence for a large exomoon orbiting Kepler-1625b}",
      journal = {Science Advances},
         year = 2018,
        month = oct,
       volume = {4},
       number = {10},
          eid = {eaav1784},
        pages = {eaav1784},
          doi = {10.1126/sciadv.aav1784},
archivePrefix = {arXiv},
       eprint = {1810.02362},
 primaryClass = {astro-ph.EP},
       adsurl = {https://ui.adsabs.harvard.edu/abs/2018SciA....4.1784T}
}

@ARTICLE{VanderWalt2011,
       author = {{Van Der Walt}, St{\'e}fan and {Colbert}, S. Chris and {Varoquaux}, Ga{\"e}l},
        title = "{The NumPy Array: A Structure for Efficient Numerical Computation}",
      journal = {Computing in Science and Engineering},
         year = 2011,
        month = mar,
       volume = {13},
       number = {2},
        pages = {22-30},
          doi = {10.1109/MCSE.2011.37},
archivePrefix = {arXiv},
       eprint = {1102.1523},
 primaryClass = {cs.MS},
       adsurl = {https://ui.adsabs.harvard.edu/abs/2011CSE....13b..22V}
}

@ARTICLE{Hunter2007,
       author = {{Hunter}, John D.},
        title = "{Matplotlib: A 2D Graphics Environment}",
      journal = {Computing in Science and Engineering},
         year = 2007,
        month = may,
       volume = {9},
       number = {3},
        pages = {90-95},
          doi = {10.1109/MCSE.2007.55},
       adsurl = {https://ui.adsabs.harvard.edu/abs/2007CSE.....9...90H}
}

@Misc{Jones2001,
    author = {Jones, Eric and Oliphant, Travis and Peterson, Pearu},
    year = 2001,
    month = jan,
    pages = {},
     Note   = "\url{https://scipy.org/}
           [Accessed: Whenever]",
    title = {SciPy: Open Source Scientific Tools for Python}}

@InProceedings{McKinney2010,
  author    = { {McKinney}, Wes},
  title     = { {D}ata {S}tructures for {S}tatistical {C}omputing in {P}ython },
  booktitle = { {P}roceedings of the 9th {P}ython in {S}cience {C}onference },
  pages     = { 56 - 61 },
  year      = { 2010 },
  editor    = { {S}t\'efan van der {W}alt and {J}arrod {M}illman },
  doi       = { 10.25080/Majora-92bf1922-00a }
}

@ARTICLE{MandelAgol2002,
       author = {{Mandel}, Kaisey and {Agol}, Eric},
        title = "{Analytic Light Curves for Planetary Transit Searches}",
      journal = {\apjl},
         year = 2002,
        month = dec,
       volume = {580},
       number = {2},
        pages = {L171-L175},
          doi = {10.1086/345520},
archivePrefix = {arXiv},
       eprint = {astro-ph/0210099},
 primaryClass = {astro-ph},
       adsurl = {https://scixplorer.org/abs/2002ApJ...580L.171M}
}

\end{document}